\documentclass[a4paper,11pt]{article}
\pdfoutput=1
\usepackage{jheppub}
\usepackage[T1]{fontenc}
\usepackage{float}
\usepackage{lmodern,booktabs,microtype,tikz,placeins}
\usepackage{comment}
\usepackage{physics}
\usepackage{amsmath}
\newcommand{\E}{\mathbb Z[\omega]}
\newcommand{\Nflux}{N_{\mathrm{flux}}}
\newcommand{\cW}{\mathcal{W}}
\newcommand{\C}{\mathbb{C}}
\newcommand{\Z}{\mathbb{Z}}
\newcommand{\bn}{\mathbf{n}}
\newcommand{\bell}{\boldsymbol{\ell}}
\newcommand{\Nf}{N_{\rm flux}}
\newcommand{\hI}{{\hat I}}
\newcommand{\hJ}{{\hat J}}
\newcommand{\tvac}{t_*}

\definecolor{KBcolor}{RGB}{0,110,115}
\newcommand{\kbnote}[1]{{\color{KBcolor}[KB: #1]}}

\makeatletter

\title{\boldmath No-go and go for complete moduli stabilisation \\in SUSY vacua of Gepner models}

\vspace*{0.5cm}
\author{Katrin Becker$^{1}$,}
\author{Mariana Gra\~na$^{2}$,}
\author{Miguel Morros$^{2}$,}
\author{and Qi You$^{1}$}
\affiliation{$^1$ Texas A\&M University, College Station, Texas 77843, USA}
\affiliation{$^2$Institut de Physique Th\'eorique,
Universit\'e Paris-Saclay, CEA, CNRS,
Orme des Merisiers, 91191 Gif-sur-Yvette CEDEX, France}

\emailAdd{kbecker@physics.tamu.edu}
\emailAdd{mariana.grana@ipht.fr}
\emailAdd{miguel.morros@ipht.fr}
\emailAdd{qi\_you@physics.tamu.edu}

\vspace{2cm}

\abstract{
Gepner models provide exactly solvable worldsheet descriptions
of type II compactifications to four dimensions, built from
tensor products of $\mathcal N=2$ minimal models.
Those without marginal $(a,c)$ deformations have no
K\"ahler moduli and, after orientifolding, are natural
candidates for complete moduli stabilisation by fluxes in
type IIB. Finding fully stabilised flux vacua within the
tadpole bound has nevertheless proven difficult.
For the models and orientifolds studied here, we derive a
necessary condition for complete moduli stabilisation in
supersymmetric Minkowski vacua at the Fermat point with purely untwisted flux.
Each nontrivial minimal-model factor must carry a nontrivial
label in at least one nonzero flux component. If an index
is missing, a selection rule forces the flux superpotential
to vanish identically on a deformation slice. The remaining
F-term equations leave a continuous family of vacua to all
orders in the complex-structure deformations.
In the standard swap orientifold of the $1^9$ model at
$\tau=e^{2\pi i/3}$, we show that flux quantisation and
the tadpole bound $N_{\rm flux}\leq12$ necessarily imply
a missing index. Consequently, every such vacuum belongs
to a family of complex dimension at least eighteen.
In the $2^6$ model, we exhibit a flux with full index
support that nevertheless leaves a continuous family of
vacua, demonstrating that the condition is not sufficient.
For the undressed $\sigma_0$ orientifold of $2^6\times0$
at $\tau=i$, we find more than $200{,}000$ inequivalent
quantised flux configurations that stabilise all moduli
and saturate the tadpole bound $N_{\rm flux}=28$.
}
\vspace{2cm}


\definecolor{reviewblue}{RGB}{20,70,155}

\begin{document}
\maketitle

\section{Introduction}
\label{sec:Intro}

Fluxes provide a perturbative mechanism for  
moduli stabilization in string theory. The 
Ramond--Ramond and Neveu--Schwarz three-form fluxes generate the
Gukov--Vafa-Witten superpotential
\cite{GVW,GKP},
\begin{equation*}
 W = \int (F-\tau H) \wedge \Omega,
\end{equation*}
which depends on the complex-structure moduli and the axiodilaton $\tau$.
In conventional type IIB Calabi-Yau orientifolds, however, the K\"ahler
moduli do not appear in this tree-level superpotential. In particular,
the overall volume remains unfixed by this mechanism, and complete
moduli stabilisation requires additional ingredients.

Compactifications without K\"ahler moduli offer a
different possibility. Gepner models give exactly solvable
worldsheet descriptions of string compactifications
\cite{Gepner1,Gepner2}, while their Landau-Ginzburg descriptions
provide polynomial representatives of complex-structure
deformations \cite{Martinec,VW,GrVW,Witten}. Models with
$h^{1,1}=0$, mirror to rigid Calabi-Yau manifolds, have no
K\"ahler moduli to stabilise. After the orientifold projection,
the remaining moduli are complex-structure fields and the
axiodilaton, all of which can enter the flux superpotential.
This possibility was explored in \cite{BBVW} and subsequently
revisited in \cite{BGRSW,BBS2023}. The classification of Gepner
spectra and the recent analysis of orientifolds without K\"ahler
moduli provide a broader set of models in which to investigate
this mechanism \cite{FKSS,MWY}.

Flux quantisation and tadpole cancellation nevertheless impose
strong restrictions. Fluxes that stabilise moduli also carry
D3-brane charge, and the available charge is bounded by the
orientifold contribution. The relation between the number of
stabilised fields and the required flux charge is the subject
of the tadpole conjecture \cite{BBGL}, which proposes that the number of moduli that can be stabilised by fluxes is bounded from above by a quantity growing linearly with the tadpole charge. Non-geometric models
allow this question to be studied away from a large-volume
approximation, using explicit periods and quantised fluxes.

Extensive searches have examined the flux charge required for
moduli stabilisation in two Gepner models without K\"ahler moduli,
the $1^9$ model~\cite{BGWW,BRSSWW,BBS2023} and the $2^6$
model~\cite{BBGMSY,RSW}. These models consist of nine copies of
the level-$1$ minimal model and six copies of the level-$2$
minimal model, respectively.
At a supersymmetric Minkowski point, the rank of the
holomorphic Hessian of $W$ counts the complex fields that are
massive at quadratic order. Some directions that are massless
at this order can be lifted by higher-order F-term equations,
while others can remain exactly flat. Cubic terms were shown
to constrain fields massless at quadratic order in the $1^9$
model~\cite{BGWW}. Higher-order lifting was studied systematically
in the $1^9$ and $2^6$ models in~\cite{BRSSWW} and~\cite{RSW},
respectively. We investigate whether the allowed fluxes can
stabilise all fields or whether the tadpole bound forces some
directions to remain exactly flat.

For the models and orientifolds analysed in
Section~\ref{sec:missing-index}, we show that a supersymmetric
Minkowski vacuum at the Fermat point lies in a continuous family
whenever its purely untwisted flux has a missing index. Here an index\footnote{Each index $i$ labels a Landau--Ginzburg field $x_i$.
A flux component labelled by $\boldsymbol{\ell}$ corresponds
to the monomial $\prod_j x_j^{\ell_j-1}$ and contains the
index $i$ if and only if $\ell_i>1$.} is missing if it is
absent from every nonzero flux component. The corresponding
period selection rule makes the flux superpotential and its
tangential derivatives vanish identically on a suitable
deformation slice. The remaining F-term equations, including
the axiodilaton equation, are fewer than the retained complex
variables. The convergence of the period expansion then allows
us to apply a local holomorphic dimension bound, which guarantees
a positive-dimensional family of vacua through the Fermat point.
Full index support is therefore necessary (but not sufficient) for complete moduli
stabilisation in these models.

In the $1^9$ model, each $(2,1)$ flux component is labelled by
a triple of indices. At the Fermat point with $\tau=\omega=e^{2\pi i/3}$,
flux quantisation and the bound $N_{\mathrm{flux}}\leq12$ alone
force at least one of the nine indices to be missing. The
orientifold projection enters the dimension count. For the
standard orientifold exchanging the first two indices, a missing
index fixed by the exchange gives a lower bound of $18$
on the local complex dimension of the vacuum family. If either
exchanged index is missing, both are missing and the bound
improves to $27$. The integral fluxes $F,H$ and the
axiodilaton remain fixed along each family.

The argument uses the holomorphic flux superpotential and
does not require an explicit K\"ahler potential. Its
all-order character refers to the dependence on the
complex-structure deformations in the local period
expansion. Questions concerning additional corrections
to the spacetime superpotential are distinct; arguments
for the persistence of non-geometric flux vacua, including
symmetry-based constraints on such corrections, have been
developed in \cite{BBVW,BBW,CHV}.

For the undressed $\sigma_0$ orientifold of $2^6\times0$,
the tadpole bound used in~\cite{BBGMSY,RSW} was revised from
$40$ to $28$ in~\cite{MWY}. The revised bound does not force
a missing index. At the Fermat point with $\tau=i$, we exhibit
a charge-$16$ flux with full index support that leaves a continuous
family of vacua. We also find $200{,}159$ quantised charge-$28$
flux configurations, inequivalent under permutations of LG variables. In each case
all $90$ complex-structure moduli and the axiodilaton acquire
masses at quadratic order. The fully stabilised solutions
of~\cite{BBGMSY,RSW} exceed the revised bound. To our knowledge,
our examples are the first supersymmetric Minkowski vacua in
$2^6$ Gepner orientifolds with all moduli stabilised at quadratic
order within the revised bound\footnote{Recently, isolated supersymmetric Minkowski vacua
were constructed in the undressed $\sigma_0$ orientifold
of the $1^3\times4_A^3\times0$ model, with all $84$
complex-structure moduli, including the twisted modulus,
and the axiodilaton massive at quadratic order. The
flux charge saturates the tadpole bound
$N_{\mathrm{flux}}=36$~\cite{DeLuca:2026fhw}.}.

The paper is organised as follows.
Section~\ref{sec:review} reviews the Landau--Ginzburg
description, flux quantisation and the distinction between
quadratic masses and complete stabilisation.
Section~\ref{sec:missing-index} develops the missing-index
argument and derives a lower bound on the local dimension
of the vacuum space valid to all orders in the
complex-structure deformations.
Section~\ref{sec:1^9} proves that the tadpole bound
and flux quantisation force a missing index in the
$1^9$ model at the Fermat point with $\tau=\omega$.
Section~\ref{sec:2^6} presents the contrasting $2^6$
backgrounds at $\tau=i$. Appendix~\ref{app:period-convergence} establishes convergence
of the period expansion.

\section{Review of moduli stabilisation in Gepner models}
\label{sec:review}

In this section we review the ingredients needed in the rest of the paper.
We follow the presentation of \cite{BBVW,BBW}, to which we
refer for further details. We are particularly interested in Gepner models without K\"ahler moduli. 

\subsection{Gepner models, Landau--Ginzburg orbifolds and orientifolds}
\label{sec:gepner}

Gepner models \cite{Gepner1,Gepner2} are exactly solvable
worldsheet descriptions of type II compactifications to four dimensions.
The internal $\mathcal{N}=(2,2)$ superconformal field theory of central charge
$c=9$ is built as a tensor product of $\mathcal{N}=2$ minimal models at level $k$,
each of central charge $c_k = 3k/(k+2)$, followed by a projection onto
states with integral total $U(1)$ charge. This projection implements the
spacetime GSO projection and ensures spacetime supersymmetry. There are 168 inequivalent tensor products of $N=2$ minimal models with total central charge $c=9$, modulo A,D,E-types of modular invariant partition functions\cite{FKSS}.

Each minimal model is the infrared fixed point of an LG theory with one or two
chiral superfield(s) and a quasi-homogeneous superpotential
\cite{Martinec,VW,GrVW}. Depending on the choice of
modular invariant, minimal models come in A-type, D-type, and E-type versions. In this
paper we concentrate on Gepner models built only from A-type factors, and all
notions introduced below are restricted to this case. An A-type factor of
level $k$ corresponds to a single field $x$ with superpotential $x^{k+2}$ at the Fermat point. The Gepner model is then the infrared limit of an LG orbifold
\begin{equation} 
\cW_0(x) = \sum_{a=1}^r x_a^{k_a+2}
  \quad \text{divided by the $\Z_H$ action} \quad
  g ~ : ~ x_a \mapsto e^{2\pi i \lambda_a/H}\, x_a ,
  \label{eq:LGorbifold}
\end{equation}
where $H=\mathrm{lcm}(k_a+2)$, $\lambda_i = H/(k_a+2)$ are the weights, and $\cW_0$ is
quasi-homogeneous of degree $H$. The $\Z_H$ orbifold implements the charge projection. Trivial factors with $k=0$ and superpotential $z^2$ are needed when the number of non-trivial factors is even.
While they do not affect the closed-string spectrum, they do affect D-brane
and orientifold charges \cite{MWY}. Whenever a
geometric phase exists, the gauged linear sigma model \cite{Witten}
connects the Gepner model to a Calabi--Yau sigma model, and the Gepner point
corresponds to the Fermat point in complex-structure moduli space.

The massless moduli correspond to the marginal chiral primaries
\cite{LVW}. In type IIB, those of the $(c,c)$ ring are
complex-structure moduli and those of the $(a,c)$ ring are K\"ahler moduli.
In the untwisted sector of the orbifold, the $(c,c)$ marginal operators correspond to the elements of the weighted-degree-$H$ component of the Jacobi ring
\begin{equation}
  \mathcal{J}(\cW_0) = \C[x_1,\dots,x_r]\big/\big(\partial_1 \cW_0,\dots,\partial_r \cW_0 \big).
  \label{eq:jacobian}
\end{equation}
Twisted sectors can contribute both types of moduli. The $1^9$
and $2^6$ models have no twisted complex-structure moduli.
Section~\ref{sec:missing-index} also treats a mixed-level model
with one such modulus.

Here we are interested in models without K\"ahler moduli \cite{FKSS,MWY}. There are twelve of them, among which four are built only from A-type factors.
\begin{equation}
  1^9,\qquad 2^6,\qquad 1^7\times4,\qquad 1^3\times4^3 
  \label{eq:Atypemodels}
\end{equation}
where the notation $k^r$ means the tensor product of $r$ models at level $k$. 

\vspace{0.5cm}
\noindent Two examples will be
central for us:
\begin{itemize}
  \item The {\bf $1^9$ model}, $\cW_0=\sum_{a=1}^9 x_a^3$ with a $\Z_3$ orbifold.
  Its untwisted complex-structure deformations are the
  $\binom{9}{3}=84$ cubics $x_ix_jx_k$ with $i<j<k$.
  \item The {\bf $2^6$ model}, $\cW_0=\sum_{i=1}^6 x_i^4$ with a $\Z_4$ orbifold.
  Its untwisted deformations are the 90 quartics with every exponent at most
  two: $15$ of type $x_i^2x_j^2$, $60$ of type $x_i^2x_jx_k$, and $15$ of
  type $x_ix_jx_kx_l$.
\end{itemize}

\vspace{0.5cm}
\paragraph{Orientifolds.}
To obtain $\mathcal{N}=1$ supersymmetry in four dimensions one gauges a B-type
parity \cite{BH,BHHW,HW}. It combines the
worldsheet parity $\Omega$ with a holomorphic involution (up to the orbifold action) $\sigma$ of the LG
fields that reverses the sign of
the superpotential, $\cW_0(\sigma x)=-\cW_0(x)$. Such actions are of the form 
\begin{equation}
  \sigma(x_i)=  e^{\frac{2\pi i m_i}{k_i+2}} e^{\frac{\pi i}{k_i+2}}\, x_{s(i)},
  \label{eq:parity}
\end{equation}
where $m_i\in\{0,\ldots,k_i+1\}$ and $s$ is an involutive
permutation of factors with equal weight. The phases must be chosen
so that $\sigma^2\in\mathbb Z_H$. The parity can be further
dressed by quantum symmetry when $H$ is even \cite{BHHW}.
A deformation $t^I\varphi_I(x)$ survives when
$\varphi_I(\sigma x)=-\varphi_I(x)$, so that the deformed
superpotential continues to reverse sign. Equivalently, the surviving
deformations are invariant under the induced action
$\varphi(x)\mapsto-\varphi(\sigma x)$. For exchanged monomials,
one retains the combinations satisfying this condition.
In a geometric description, the fixed loci are interpreted as
orientifold planes. In the LG description, their D3-brane charge
$Q_{\rm O3}$ is computed from the overlap of the crosscap state
with the Ramond ground states \cite{HW,BBVW}.
The classification of the B-type orientifolds considered here,
together with their O-plane charges, is given in \cite{MWY}.

For the $1^9$ model we use the orientifold of \cite{BBVW}, with
involution
\begin{equation}
 \sigma( x_1,x_2,x_3,\dots,x_9)=-(x_2,x_1,x_3,\dots,x_9).
  \label{eq:19orientifold}
\end{equation}
$63$ complex-structure moduli survive the involution: $35$ from $x_ix_jx_k$ with
$3\leq i<j<k\leq9$, $7$ from $x_1x_2x_i$ with
$3\leq i\leq9$, and $21$ from the invariant combinations
$(x_1+x_2)x_ix_j$ with $3\leq i<j\leq9$. Its O-plane charge, in covering-space units, is \cite{BBVW,MWY}
\begin{equation}
    Q_{\rm O3}=-12 \, .
\end{equation}

For the $2^6$ model we use the orientifold with the largest magnitude of D3-brane charge among the $2^6$ orientifolds  \cite{MWY}, corresponding to the undressed involution of the $2^6 \times 0$ model, given by 
\begin{equation}
\sigma(x_1,\ldots,x_6,y)
=(e^{\pi i/4}x_1,\ldots,e^{\pi i/4}x_6,iy)\, , 
  \label{eq:26orientifold}
\end{equation}
where $y$ is the chiral field of the trivial level-zero factor,
with superpotential $y^2$. This factor does not change the
closed-string spectrum, but affects boundary and crosscap charges.
Here $\sigma^2=g$, so its square is an orbifold group element.
All $90$ complex-structure moduli survive this parity. Its O-plane charge, in covering-space units, is \cite{MWY}
\begin{equation}
    Q_{\rm O3}=-28 \, .
\end{equation}


The complex-structure moduli $t^I$ are the parameters of the marginal deformations of the worldsheet
superpotential which away from the Fermat point, i.e. at $t^I\neq 0$, reads
\begin{equation}
  \cW(x;t) \;=\; \cW_0(x) \;+\; \sum_{I=1}^{h^{2,1}_-} t^I\, \varphi_I(x) ,
  \label{eq:deformedW}
\end{equation}
where $\varphi_I$ are representatives of the degree-$H$ elements of $\mathcal J(\cW_0)$
that survive the orientifold projection. When we write
the polynomial using all untwisted monomials, the orientifold is
imposed by identifying their coefficients. In
the $1^9$ model, $I=ijk\, , \,  i<j<k$ so that $\varphi_I=x_ix_jx_k$, and the full world-sheet superpotential is 
\begin{equation}
  \cW_{1^9}(x;t) \;=\; \sum_{i=1}^9 x_i^3
  + \sum_{i<j<k} t^{ijk}\,x_i \, x_j \, x_k  .
  \label{eq:deformedW19}
\end{equation}
No monomial containing $x_i^2$ appears, since $x_i^2\propto\partial_i\cW_0$.

For $2^6$, the deformations are the 90 quartic monomials listed above:
\begin{equation}
  \cW_{2^6}(x;t)
  =\sum_{i=1}^6x_i^4
   +\sum_{\substack{1\leq i\leq j\leq k\leq l\leq6\\
                    i<k,\;j<l}}
       t^{ijkl}\,x_i x_j x_k x_l .
  \label{eq:deformedW26}
\end{equation}
The inequalities exclude any exponent greater than two; no monomial
containing $x_i^3$ appears, since $x_i^3\propto\partial_i\cW_0$. 
The undeformed quadratic term $y^2$ of the trivial factor is
suppressed in \eqref{eq:deformedW26}.

The parameters $t^I$ are local holomorphic coordinates for
complex-structure deformations near the Fermat point.
The polynomial \eqref{eq:deformedW} specifies the corresponding
family of LG theories, whose worldsheet superpotential is
protected along the renormalisation-group flow by the
non-renormalisation theorem \cite{MirrorSymmetry}.
The periods and the spacetime flux superpotential depend
nonlinearly on these parameters through the exponential
$e^{-\cW(x;t)}$ in the period integrals.
This worldsheet description captures the holomorphic
deformation data directly in the string-scale regime.

The holomorphic three-form and its periods admit an LG representation
\cite{Cecotti,BCdOFHJQ,HIV}. Up to a common normalisation,
which we absorb into $\Omega$, the periods are
\begin{equation}
  \Pi_{\bn}(t)
  :=\int_{\Gamma_{\bn}}\Omega(t)
  =\int_{\Gamma_{\bn}}e^{-\cW(x;t)}\,d^rx,
  \label{eq:LGperiod}
\end{equation}
where $\bn=(n_1,\ldots,n_r)$ with
$n_i\in\{0,\ldots,k_i\}$.
In the LG integral, $\Gamma_{\bn}$ is represented by a product
of one-variable contours, with orbifold completion understood.
For the invariant insertions considered here, adding quadratic trivial factors contributes
only a common, moduli-independent normalisation to the integral.
The orbifold cycles labelled this way can be linearly dependent;
an integral basis is chosen when imposing flux quantisation
\cite{BBVW,BBS2023,BBGMSY}.

For the $i$th factor, the single-variable integral is
\begin{equation}
  \pi^{(i)}_{n,l}
  :=\int_{\Gamma_n^{(i)}}e^{-x_i^{k_i+2}}x_i^{l-1}\,dx_i
  =\frac{1}{k_i+2}\,
    \omega_i^{nl}(1-\omega_i^l)
    \Gamma\!\left(\frac{l}{k_i+2}\right),
  \label{eq:onevar}
\end{equation}
where $l\geq1$ and
\begin{equation}
  \omega_i:=e^{2\pi i/(k_i+2)}.
  \label{omega}
\end{equation}
At the Fermat point, every period derivative therefore factorises:
\begin{equation}
\begin{aligned}
  \left.\partial_{I_1}\cdots\partial_{I_p}\Pi_{\bn}\right|_{t=0}
  &=(-1)^p\int_{\Gamma_{\bn}}
    \varphi_{I_1}\cdots\varphi_{I_p}e^{-\cW_0}\,d^rx\\
  &=(-1)^p\prod_{i=1}^r\pi^{(i)}_{n_i,q_i+1},
\end{aligned}
  \label{eq:derivatives}
\end{equation}
where $q_i$ is the total power of $x_i$ in the product
$\varphi_{I_1}\cdots\varphi_{I_p}$.
For orientifold combinations of monomials, this formula applies
term by term. The cohomology normalisations used for flux
quantisation are specified below.
The integrals \eqref{eq:LGperiod} converge for small $t$ and define
holomorphic functions with convergent Taylor expansions
(see Appendix~\ref{app:period-convergence}). Hence \eqref{eq:derivatives} determines the
periods, and with them the spacetime superpotential, exactly on a
neighbourhood of the Fermat point, with no truncation in $t$.

The complex cohomology classes associated with the untwisted Ramond
ground states are labelled by
\begin{equation}
  \bell=(\ell_1,\ldots,\ell_r),\qquad
  \ell_i\in\{1,\ldots,k_i+1\},
\end{equation}
subject to the orbifold projection. Up to label-dependent
normalisation constants, their LG representatives are
$x^{\bell-\mathbf1}e^{-\cW_0}d^rx$, where
$x^{\bell-\mathbf1}:=\prod_i x_i^{\ell_i-1}$.
Writing such a class generically as $\Omega_{\bell}$, its Hodge type
at Fermat is fixed by the weighted degree:
\begin{equation}
  \Omega_{\bell}\in H^{3-p,p}
  \quad\Longleftrightarrow\quad
  \sum_i \lambda_i(\ell_i-1)=pH,\qquad p=0,1,2,3.
  \label{eq:hodge}
\end{equation}
In particular, $H^{2,1}$ is spanned by the classes associated with
the marginal deformations. For $1^9$, the four Hodge types
$H^{3,0}$, $H^{2,1}$, $H^{1,2}$ and $H^{0,3}$ correspond to
$\sum_i\ell_i=9,12,15,18$, respectively. For $2^6$, they correspond
to $\sum_i\ell_i=6,10,14,18$.

We use different cohomology normalisations for the two models.
For $1^9$, we denote the classes by $\Omega_{\bell}$ and use the
$\Omega$-basis and orbifold-cycle conventions of \cite{BRSSWW}:
\begin{equation}
  \int_{\Gamma_{\bn}}\Omega_{\bell}
  =\frac{1}{3^8}\,\omega^{\bn\cdot\bell}
    \prod_{i=1}^9(1-\omega^{\ell_i}),
  \quad \sum_{j=1}^9\ell_j=12,
  \quad \omega:=e^{2\pi i/3}.
  \label{eq:pairing}
\end{equation}
For $2^6$, we denote the $(2,1)$-forms in the normalisation
of~\cite{BBGMSY} by $\chi_{\bell}$. Their periods are
\begin{equation}
  \int_{\Gamma_{\bn}}\chi_{\bell}
  =i^{\bn\cdot\bell}\prod_{j=1}^6(1-i^{\ell_j}),
  \qquad \sum_{j=1}^6\ell_j=10.
  \label{eq:pairing26}
\end{equation}
The prefactors in these periods depend on the normalisation
of the cohomology classes and the choice of integral cycles.
In particular, the Gamma-function factors appearing in
\eqref{eq:onevar} are absorbed into the definition of the
cohomology basis\footnote{That being said, the cohomology classes $\chi_{\boldsymbol\ell}$ correspond
to the LG monomials $\prod_i x_i^{\ell_i-1}$ up to
$\boldsymbol\ell$-dependent normalisation factors.}.

\subsection{Fluxes and the spacetime superpotential}
\label{sec:fluxes}

We turn on Ramond-Ramond and Neveu-Schwarz three-form fluxes $F$ and $H$,
combined with the axiodilaton $\tau=C_0+ie^{-\phi}$ into $G=F-\tau H$. We
only consider fluxes along untwisted cohomology, since the complex-structure moduli and the corresponding
three-form classes of the $1^9$ and $2^6$ models lie in the
untwisted sector. Flux quantisation
requires
\begin{equation}
 N_\bn =  \int_{\Gamma_\bn} F\in\Z,\qquad M_\bn = \int_{\Gamma_\bn} H\in\Z ,
  \label{eq:quantisation}
\end{equation}
in covering-space conventions \cite{BBVW,MWY}. Fluxes must
also be compatible with the orientifold, which identifies the components
related by $\sigma$.

Fluxes generate a spacetime Gukov--Vafa--Witten superpotential
\begin{equation}
  W(t,\tau) \;=\; \int (F-\tau H)\wedge\Omega(t)
  \;=\; \sum_\bn \bigl(N^\bn-\tau M^\bn\bigr)\,\Pi_\bn(t),
  \label{eq:GVW}
\end{equation}
Here the sum is over an integral cycle basis and $\Pi_{\bn}$
are the periods \eqref{eq:LGperiod}. The upper-index coefficients
are defined by expanding $F=\sum_{\bn}N^{\bn}\gamma_{\bn}$ and
$H=\sum_{\bn}M^{\bn}\gamma_{\bn}$ in the integral cohomology
basis $\gamma_{\bn}$ Poincar\'e dual to $\Gamma_{\bn}$, with
orientations chosen so that
$\int\gamma_{\bn}\wedge\alpha=\int_{\Gamma_{\bn}}\alpha$ for any closed three-form $\alpha$.
They are related to the lower-index flux periods by
\[
  N_{\mathbf m}=\sum_{\bn}I_{\mathbf m\bn}N^{\bn},
  \qquad
  M_{\mathbf m}=\sum_{\bn}I_{\mathbf m\bn}M^{\bn},
  \qquad
   I_{\mathbf m\bn}:=\int_{\Gamma_{\mathbf m}}\gamma_{\bn}.
\]
Through \eqref{eq:derivatives}, all derivatives of $W$
with respect to the complex-structure moduli $t$ at the Fermat point are known
in closed form.

\paragraph{Tadpole.}
The fluxes carry D3-brane charge, given by
\begin{equation}
  N_{\rm flux} \;=\; \int F\wedge H \;=\; \frac{1}{\tau-\bar\tau}\int G\wedge\bar G .
  \label{eq:Nflux}
\end{equation}
In the covering space, tadpole cancellation reads
$N_{\rm flux}+N_{\rm D3}+Q_{\rm O3}=0$
\cite{BBVW,MWY}. For the supersymmetric Minkowski fluxes
considered below, $N_{\rm flux}>0$ for any nonzero flux, and in the absence
of anti-branes the tadpole condition becomes the bound
\begin{equation}
  0 \;<\; N_{\rm flux} \;\le\; |Q_{\rm O3}| .
  \label{eq:tadpolebound}
\end{equation}
For the $1^9$ orientifold with involution \eqref{eq:19orientifold} this gives
$N_{\rm flux}\le12$, while for the $2^6\times0$ model with involution \eqref{eq:26orientifold}, the requirement is $\Nf \le 28$.

In these non-geometric models the volume is of order the
string scale and the string coupling need not be small. The
Landau--Ginzburg description incorporates the $\alpha'$ corrections
to the periods. Arguments for the exactness of the flux
superpotential~\eqref{eq:GVW} also use BPS domain
walls~\cite{BBVW,BBW}. At fixed moduli, the wall tension is
proportional to $|\Delta W|$, with the usual K\"ahler factor.
D5- and NS5-branes wrapping three-cycles give domain walls across
which the fluxes $F$ and $H$, respectively, jump. The corresponding
changes in $W$ are thus constrained by the BPS tensions.
There are no divisors for Euclidean D3-branes to wrap in these
models with $h^{1,1}=0$, and D$(-1)$-instantons have been argued
not to contribute to $W$~\cite{BBVW,BGWW}.

It has been argued~\cite{CHV} that the supersymmetric Minkowski
vacua at the Fermat point of the $1^9$ and $2^6$ models at
$\tau=e^{2\pi i/3}$ and $\tau=i$, respectively, persist provided
non-perturbative corrections respect the Fermat symmetries and
the $SL(2,\mathbb Z)$ transformation law of $W$, with the
flux-dependent part linear in $F$ and $H$. This argument concerns
the reference vacuum. Our all-orders statements about families
of vacua concern the local period expansion of~\eqref{eq:GVW}
in the complex-structure deformations.

The K\"ahler potential, by contrast, receives unknown perturbative and
non-perturbative corrections, which are not under control at strong
coupling. The analysis below is therefore formulated so that it does not
depend on the K\"ahler potential.

\subsection*{Supersymmetric Minkowski vacua}
\label{sec:susyMink}

Denote collectively by $t^{\hat I}=(t^I,\tau)$ the surviving complex-structure
moduli and the axiodilaton.  The F-term scalar potential is
\begin{equation}
  V_F \;=\; e^{K}\Bigl(K^{\hI\bar \hJ} D_{\hat I}W\,\overline{D_\hJ W}-3|W|^2\Bigr),
  \qquad D_{\hat I}W=\partial_{\hat I}W+K_{\hat I}\,W .
  \label{eq:VF}
\end{equation}
Supersymmetric Minkowski vacua satisfy
\begin{equation}
  W=0,\qquad \partial_{t^I}W=0,\qquad \partial_\tau W=0 .
  \label{eq:susy}
\end{equation}
Since $W=0$, the covariant derivatives reduce to ordinary derivatives. The
conditions \eqref{eq:susy} therefore involve the holomorphic superpotential
only, and $V_F=0$ for any non-degenerate, positive-definite K\"ahler metric.

The three conditions in \eqref{eq:susy} require respectively the (0,3), (1,2) and (3,0) components of $G$ in the Hodge decomposition to vanish. 
Thus $G$ must be of Hodge type $(2,1)$ at the vacuum.
At the Fermat point this condition takes the form
\begin{equation}
  G=F-\tau H=\sum_{\boldsymbol\ell}A^{\boldsymbol\ell}\Omega_{\boldsymbol\ell} \, ,
    \label{eq:Gexp}  \,
 \end{equation}
where every contributing label $\boldsymbol\ell$ has entries
$\ell_i\in\{1,\ldots,k_i+1\}$ satisfying \eqref{eq:hodge}
with $p=1$. Such fluxes are imaginary self-dual, and $\Nf$ is positive
for nonzero flux. Before the orientifold projection, these labels
are in one-to-one correspondence with the untwisted
complex-structure moduli $t^I$, labelled by $ijk$ in the
$1^9$ model \eqref{eq:deformedW19} and by $ijkl$ in the
$2^6$ model \eqref{eq:deformedW26}. In both cases,
$\ell_i-1$ counts the number of occurrences of the index $i$
in the corresponding label. For example, $t^{iijk}$ in the
$2^6$ model corresponds to $\ell_i=3$, $\ell_j=\ell_k=2$,
with all remaining entries equal to $1$.

In the following, we work at the symmetric axiodilaton values
\begin{equation}
  \tau=\omega=e^{2\pi i/3}\quad\text{for }1^9,
  \qquad
  \tau=i\quad\text{for }2^6.
\end{equation}
At these values, flux quantisation implies that the periods
$\int_{\Gamma_{\bn}}G=N_{\bn}-\tau M_{\bn}$ lie in the
Eisenstein integers $\mathbb Z[\omega]$ for $1^9$ and the
Gaussian integers $\mathbb Z[i]$ for $2^6$.

\subsection*{Superpotential selection rules}

The spacetime Gukov--Vafa--Witten superpotential follows
selection rules that arise from the individual Fermat phase
symmetries~\cite{BGWW,RSW,BRSSWW,BBS2023,CHV}. To derive them,
we use the following expansion about the Fermat point $t=0$
at fixed $\tau=\tau_0$
\begin{equation}\label{sfive-Taylor}
 W(t,\tau_0)=\sum_{p=0}^{\infty}\frac1{p!}
 \sum_{I_1,\ldots,I_p}
 \left.\partial_{I_1}\cdots\partial_{I_p}W\right|_0
 t^{I_1}\cdots t^{I_p},
\end{equation}
where the term with $p=0$ is $W(0,\tau_0)$.
Each coefficient is obtained by differentiating the periods:
\begin{equation}\label{sfive-periodderivatives}
 \left.\partial_{I_1}\cdots\partial_{I_p}W\right|_0
 =\sum_{\mathbf n}(N^{\mathbf n}-\tau_0 M^{\mathbf n})
 \left.\partial_{I_1}\cdots\partial_{I_p}\Pi_{\mathbf n}\right|_0.
\end{equation}

Differentiation inserts the product $\varphi_{I_1}\cdots\varphi_{I_p}$
in the Landau--Ginzburg integral~\eqref{eq:derivatives}. If $q_i$
is the total power of $x_i$ in this product, the dependence on
the cycle label $\bn$ is
\begin{equation}\label{sfive-effectiveL}
 \left.\partial_{I_1}\cdots\partial_{I_p}\Pi_{\bn}\right|_{t=0}
 \propto \prod_{i=1}^{r}\omega_i^{n_i(q_i+1)},
 \qquad \omega_i=e^{2\pi i/(k_i+2)}.
\end{equation}

At the Fermat point the Hodge type of $\Omega_{\bell}$ is
given by~\eqref{eq:hodge}. For equal levels, as in a $k^r$
model, this simplifies to
\begin{equation}
  \Omega_{\bell}\in H^{3-p,p} \, \quad \text{if} \quad
  \sum_i (\ell_i-1)=p (k+2),\qquad p=0,1,2,3.
  \label{eq:hodgek^r}
\end{equation}
For arbitrary levels, consider the phase rotation
$x_i\mapsto\omega_i x_i$ before the orientifold projection.
The form $\Omega_{\bell}$ transforms by $\omega_i^{\ell_i}$.
Invariance of the intersection pairing under each such rotation
therefore requires
\[
 \int\Omega_{\bell}\wedge\Omega_{\bell'}\neq0
 \quad\Longrightarrow\quad
 \ell_i+\ell'_i\equiv0\pmod{k_i+2}
 \qquad\text{for every }i.
\]
In particular, complex conjugation sends $\ell_i$ to
$k_i+2-\ell_i$. By~\eqref{sfive-effectiveL}, the differentiated
form carries label $q_i+1$ modulo $k_i+2$, where the extra
unit comes from $\mathrm{d}x_i$. To apply the pairing condition
to each flux component, we write
\begin{equation}\label{eq:W-expansion}
W(t,\tau_0)=
\sum_{p=0}^{\infty}\frac{1}{p!}
\sum_{I_1,\ldots,I_p}
\sum_{\bell}
A^{\bell}\,C_{\bell;I_1\ldots I_p}\,
t^{I_1}\cdots t^{I_p},
\end{equation}
where $C_{\bell;I_1\ldots I_p}$ are numerical coefficients
determined by the period derivatives. The selection rule
then states that
\begin{equation}\label{eq:selection}
C_{\bell;I_1\ldots I_p}\neq 0
\quad\Longrightarrow\quad
\ell_i+q_i+1\equiv 0{\pmod{k_i+2}}
\qquad\text{for every }i,
\end{equation}
where $q_i$ is the total power of $x_i$ in the product of
deformation monomials $\varphi_{I_1}\cdots\varphi_{I_p}$.
For orientifold combinations of monomials, the selection
rule is applied term by term.

\subsection{Moduli stabilisation at quadratic order and beyond}
\label{sec:stabilisation}

We now study the local space of supersymmetric Minkowski vacua. Let $\tvac$ be a solution to \eqref{eq:susy} and define the
holomorphic Hessian
$\mathcal H_{\hat I\hat J}:=
\left.\partial_{\hat I}\partial_{\hat J}W\right|_{\tvac}$.
The Hermitian quadratic form in the scalar potential is
\begin{equation}
  \mathcal Q_{\hat I\bar{\hat J}}
  :=\left.\partial_{\hat I}\partial_{\bar{\hat J}}V_F\right|_{\tvac}
  =e^{K(\tvac)}\sum_{\hat K,\hat L}
    \mathcal H_{\hat I\hat K}
    K^{\hat K\bar{\hat L}}(\tvac)
    \overline{\mathcal H_{\hat J\hat L}}.
  \label{eq:massmatrix}
\end{equation}
The purely holomorphic and antiholomorphic second derivatives of
$V_F$ vanish at this supersymmetric Minkowski point. The physical
mass matrix $M$ follows by canonically normalising the kinetic term.
Since the K\"ahler metric is positive definite and non-degenerate,
this normalisation does not change the rank, and
$\operatorname{rank}M^2=\operatorname{rank}\mathcal H$
\cite{BGRSW,BBS2023}. Thus the number of complex fields massless at
quadratic order is
\begin{equation}
  n_{\rm massless}
  =n_{\rm moduli}-\operatorname{rank}\mathcal H,
  \label{eq:massless}
\end{equation}
independently of the explicit K\"ahler potential, subject to the
regularity and positivity assumptions just stated.

As emphasized in \cite{BRSSWW,RSW}, a field massless at quadratic order need not be a flat direction:
higher-order terms in the superpotential can obstruct its deformation. For fixed integral fluxes, the local space of supersymmetric
Minkowski vacua is
\begin{equation}
  \mathcal V
  =
  \left\{
    t \;\middle|\;
    W(t)=0,\quad
    \frac{\partial W}{\partial t^{\hat I}}(t)=0
    \quad\text{for all }\hat I=1,\ldots,n
  \right\},
  \label{eq:vacuumset}
\end{equation}
where $t=(t^{\hat I})$ collectively denotes the complex-structure
moduli and the axiodilaton, and $n=n_{\rm moduli}$. All moduli are
stabilised precisely when $\tvac$ is an isolated point of $\mathcal{V}$,
that is, when $\dim_{\tvac}\mathcal{V}=0$. 
The number of fields massless at quadratic order equals
$\dim_{\mathbb C}\ker\mathcal H$. It gives an upper bound on
$\dim_{\tvac}\mathcal V$, which need not be saturated: higher-order
F-term equations can obstruct some of these infinitesimal
deformations.

Three simple toy examples with two moduli illustrate this:
\begin{equation}
    W_1(u,s)=u^2+s^2 \ , \quad  W_2(u,s)=u^2s , \quad W_3(u,s)=u^3+s^3 \  \ .
\end{equation}
For all of them, the origin is a critical point. For $W_1$ both fields are massive and the critical point is isolated. For $W_2$ on the contrary, both fields are massless at the origin, but the space of vacua is only one-dimensional; only points of the form $(u,s)=(0,s)$ are supersymmetric Minkowski
  vacua, and thus only $s$ is a genuine flat direction. For $W_3$ both fields are again massless, yet the origin is an isolated critical point. 

An invertible Hessian already proves local isolation by the
holomorphic inverse function theorem. When the Hessian has a
kernel, higher-order F-terms may obstruct some of the massless
directions. Cubic terms were shown to do so in the $1^9$
model~\cite{BGWW}. Higher-order lifting was studied systematically
in the $1^9$ and $2^6$ models in~\cite{BRSSWW} and~\cite{RSW},
respectively. A family of solutions to a finite truncation may
fail to persist at higher orders. In Section~\ref{sec:missing-index}
we use the selection rules and convergence of the period expansion
to prove that $W$ vanishes identically on a deformation slice
and to bound the local dimension of the vacuum family from below.

\section{Missing index and flat directions of the potential to all orders in  A-type models}
\label{sec:missing-index}

In the models and orientifolds analysed in this section,
a missing index in the flux prevents a supersymmetric Minkowski
vacuum at the Fermat point from being isolated. We fix the integral fluxes $F$ and $H$ and assume that
$G=F-\tau_0 H$ has only untwisted $(2,1)$ components at the
reference vacuum $\tvac=(0,\tau_0)$. We first consider models
without twisted complex-structure moduli, then include a twisted
modulus in the mixed-level example below.

Writing the flux $G$ as in \eqref{eq:Gexp}, we say that
an index $i$ is \emph{missing} if the variable $x_i$ does
not appear in any of the monomials representing the
nonzero flux components. Since the power of $x_i$ in
each such monomial is $\ell_i-1$, this condition is
equivalent to
\[
 A^{\bell}=0 \qquad\text{whenever}\qquad \ell_i>1.
\]
Here and throughout this section we consider only indices
associated with nontrivial minimal-model factors.

Let us first consider a $k^r$ model. Suppose that the last
index $r$ is missing from the flux and that the orientifold does
not exchange $x_r$ with another variable. We will return to the
case of exchanged indices below.

We divide the complex-structure moduli into $k+1$ disjoint sets
$\mathcal T_p$, with $p=0,\ldots,k$, according to the power of
$x_r$ in the corresponding deformation monomial $\varphi_I$.
Thus $t^I\in\mathcal T_p$ if $x_r$ occurs precisely $p$ times
in $\varphi_I$. Since the permutation (if any) fixes $r$, all monomials in a given
orientifold combination have the same power of $x_r$. We denote by $n_p$ the number of independent
moduli in $\mathcal T_p$. For example, in the $2^6$ model we have
\[
\begin{aligned}
\mathcal T_0 &= \{t^{ijkl},t^{iijk},t^{iijj}\},
& n_0 &= 45,\\
\mathcal T_1 &= \{t^{ijk6},t^{iij6}\},
& n_1 &= 30,\\
\mathcal T_2 &= \{t^{ij66},t^{ii66}\},
& n_2 &= 15,
\end{aligned}
\]
where different letters denote distinct indices ranging from
1 to 5, and each monomial is counted only once. Since the index $r$ is missing from the flux, we have
\begin{equation}
 A^{\bell}=0 \qquad \text{unless}\qquad \ell_r=1.
\end{equation}
Consider a term $t^{I_1}\cdots t^{I_n}$ in the Taylor expansion
of the superpotential, with $t^{I_j}\in\mathcal T_{p_j}$.
The total power of $x_r$ in the product of the corresponding
deformation monomials is $q_r=p_1+\cdots+p_n$.
Since $\ell_r=1$, the selection rule \eqref{eq:selection}
applied to the last index implies that such a term can occur
only if
\begin{equation}\label{eq:Wk}
 p_1+\cdots+p_n\equiv k\pmod{k+2}.
\end{equation}
For example, in the $2^6$ model the allowed values of $q_6$
are $2,6,10,\ldots$. At quadratic order, the only possible
couplings are therefore between a modulus in $\mathcal T_0$
and one in $\mathcal T_2$, or between two moduli in
$\mathcal T_1$. At cubic order, the possible combinations
of powers are $(0,0,2)$, $(0,1,1)$ and $(2,2,2)$, up to
permutations. The selection rules \eqref{eq:selection}
at the remaining indices must, of course, also be satisfied.
In particular, no term involving exclusively moduli in
$\mathcal T_0$ can occur in the superpotential, at any order.

We now restrict to the subspace $U$ of moduli space
on which only the $n_0$ complex-structure moduli belonging
to $\mathcal T_0$ are allowed to vary. We keep the axiodilaton
fixed at its value $\tau_0$ at the reference vacuum. Thus
\begin{equation}
 U=\left\{ t^I=0\quad\text{for all }t^I\notin\mathcal T_0,
 \qquad \tau=\tau_0\right\}.
\end{equation}
Since none of the corresponding deformation monomials
contains $x_r$, we have $q_r=0$. The selection rule
\eqref{eq:Wk} therefore implies
\begin{equation}
\label{eq:WU}
 W|_U=0
\end{equation}
to all orders in the complex-structure deformations. By the convergence of the period expansion established in
Appendix~\ref{app:period-convergence}, the vanishing of all
Taylor coefficients implies that $W$ vanishes identically
on $U$ in a neighbourhood of $\tvac$.

We now consider the F-term equations for the
complex-structure moduli. We first differentiate the
superpotential and then restrict to $U$.

Consider a derivative with respect to a modulus
$t^I\in\mathcal T_p$. The corresponding deformation
monomial $\varphi_I$ contributes $p$ powers of $x_r$.
Since all remaining moduli belong to $\mathcal T_0$,
the selection rule \eqref{eq:Wk} reduces to
\begin{equation}
 p\equiv k\pmod{k+2}.
\end{equation}
Since $0\leq p\leq k$, this condition can only be
satisfied for $p=k$. Consequently,
\begin{equation}
 \left.\frac{\partial W}{\partial t^I}\right|_U=0
 \qquad\text{for all }t^I\in\mathcal T_p,\quad p<k.
\end{equation}
Only the $n_k$ F-term equations associated with the
moduli in $\mathcal T_k$ remain to be imposed. For example, in the $2^6$ model with missing index $6$,
these are the 15 equations
\begin{equation}
 \left.\frac{\partial W}{\partial t^{ij66}}\right|_U=0,
 \qquad 1\leq i\leq j\leq 5.
\end{equation}
These are holomorphic equations in the 45 moduli
belonging to $\mathcal T_0$.
Although we keep the axiodilaton fixed at $\tau=\tau_0$,
we must still impose its F-term equation. Differentiating
the flux superpotential before restricting to $U$, we obtain
\begin{equation}
 \left.\frac{\partial W}{\partial\tau}\right|_U
 = -\left.\int H\wedge\Omega(t)\right|_U=0.
\end{equation}
This gives one additional holomorphic equation in the $n_0$
complex-structure moduli belonging to $\mathcal T_0$.

We are thus left with at most $n_k+1$ holomorphic equations
in $n_0$ complex variables, all of which are satisfied at the
Fermat point. The crucial observation is that each holomorphic
equation can reduce the complex dimension of the solution
space by at most one~\cite{Demailly}. We therefore obtain
\begin{equation}\label{dimvacua}
 \dim_{\mathbb C}\mathcal V
 \geq \dim_{\mathbb C}(\mathcal V\cap U)
 \geq n_0-n_k-1,
\end{equation}
where $\dim_{\mathbb C}\mathcal V$ is understood to be the local dimension at the Fermat point, namely $ \dim_{\tvac}\mathcal V$ defined in \autoref{sec:review}.
Whenever this lower bound is strictly positive, the
supersymmetric Minkowski vacuum at the Fermat point
cannot be isolated\footnote{For a given model and orientifold, determining
whether this lower bound is strictly positive reduces to
a counting problem for the surviving deformation monomials.}. Notice that higher-order terms in the
superpotential can modify these equations but cannot
increase their number.

For the $2^6$ model with the orientifold action
\eqref{eq:26orientifold}, which does not exchange any
indices, we have $n_0=45$ and $n_2=15$. Equation
\eqref{dimvacua} therefore gives
\begin{equation}\label{dimvacua26}
 \dim_{\mathbb C}\mathcal V\geq 45-15-1=29.
\end{equation}
Thus, a single missing index in the flux guarantees a family
of supersymmetric Minkowski vacua of complex dimension
at least 29!

The argument extends to A-type models with factors of different
levels, $k_1^{r_1}\times k_2^{r_2}\times\cdots$.
If the missing index belongs to a factor of level $k_i$,
the selection rule for this index becomes
\[
 q_i\equiv k_i\pmod{k_i+2}.
\]
The counting therefore depends on which index is missing. Consider, for example, the $1^3\times4_A^3\times0$ model.
The Fermat polynomial is
\[
 \mathcal W_0=\sum_{i=1}^3x_i^3+\sum_{j=1}^3y_j^6+z^2.
\]
We consider the undressed $\sigma_0$ orientifold of
\cite{DeLuca:2026fhw}, with no permutation of the LG
variables and an O-plane charge of $-36$ in covering-space
units. This orientifold retains all $83$ untwisted
complex-structure moduli and one twisted modulus $T$.
In particular, the marginal state associated with $T$
in the $g^3$-twisted sector has the same parity eigenvalue
as the untwisted marginal states, where $g$ generates
the $\mathbb Z_6$ orbifold. Dressing the parity by the
generator of the quantum symmetry reverses this eigenvalue
in the twisted sector and projects out $T$.\footnote{
The assignment of the twisted modulus to the undressed
and quantum-dressed orientifolds was interchanged in
\cite{MWY}. We follow the explicit parity computation
in Appendix~B of \cite{DeLuca:2026fhw}.}

We assume that the flux has only untwisted $(2,1)$
components. The untwisted deformation monomials are
\[
 x_1^{a_1}x_2^{a_2}x_3^{a_3}
 y_1^{b_1}y_2^{b_2}y_3^{b_3},
 \qquad
 2\sum_i a_i+\sum_j b_j=6,
 \qquad a_i\in\{0,1\},\quad b_j\in\{0,\ldots,4\}.
\]

We further restrict the subspace $U$ by setting $T=0$.
Since $T$ belongs to the $g^3$-twisted sector, the generator
of the quantum $\mathbb Z_6$ symmetry acts as $T\mapsto -T$
and leaves the untwisted moduli and fluxes invariant.
The flux superpotential is therefore even in $T$
\cite[discussion following eq.~(17)]{DeLuca:2026fhw}, so that
\[
 \left.\frac{\partial W}{\partial T}\right|_U=0
\]
identically. The twisted modulus thus imposes no additional
constraint on $U$, and the dimension bound \eqref{dimvacua}
applies without modification.\\

\noindent\emph{Missing index $x_3$.}
We count the deformation monomials that do not contain $x_3$
according to whether they contain zero, one or two of the
remaining cubic variables $x_1,x_2$. This gives
\[
 n_0=19+30+6=55.
\]
For example, the first 19 are the degree-six monomials in
$y_1,y_2,y_3$. Of the $\binom{8}{2}=28$ possible monomials,
nine contain a power greater than four and are therefore
excluded. The remaining $83-55=28$ deformation monomials
are linear in $x_3$, so that $n_1=28$. We obtain
\[
 \dim_{\mathbb C}\mathcal V\geq55-28-1=26.
\]

\noindent\emph{Missing index $y_3$.}
Counting the deformation monomials that do not contain $y_3$
according to whether they contain zero, one, two or three
cubic variables gives
\[
 n_0=3+15+9+1=28.
\]
There are precisely six deformation monomials containing
$y_3^4$,
\[
 y_3^4x_1,\quad y_3^4x_2,\quad y_3^4x_3,\quad
 y_3^4y_1^2,\quad y_3^4y_1y_2,\quad y_3^4y_2^2.
\]
Thus $n_4=6$ and we obtain
\[
 \dim_{\mathbb C}\mathcal V\geq28-6-1=21.
\]

In both cases, the final subtraction accounts for the
axiodilaton F-term. The same dimension bounds hold for
the quantum-dressed parity, for which $T$ is projected out.\\

Let us now consider a $k^r$ model with an orientifold
that exchanges $x_1$ and $x_2$. By orientifold invariance,
if one of these indices is missing from the flux, so is
the other. We allow only deformations containing neither
variable to vary. The selection rules for the two missing indices require
\[
 q_1\equiv k\pmod{k+2},\qquad
 q_2\equiv k\pmod{k+2}.
\]
Consequently, for a complex-structure F-term to survive,
the monomial inserted by differentiation must contain
the factor $x_1^kx_2^k$. Since every deformation monomial
has degree $k+2$, this is possible only if
\[
 2k\leq k+2,\qquad\text{i.e.}\qquad k\leq2.
\]
Interestingly, for $k>2$ all untwisted complex-structure
F-term equations vanish identically on this subspace.
In the absence of twisted moduli, only the axiodilaton
equation remains. Consequently, whenever at least two
independent deformations survive on this subspace,
full moduli stabilisation is impossible.

We now consider the $1^9$ model with the orientifold
action \eqref{eq:19orientifold}, which exchanges $x_1$ and $x_2$.
The 63 surviving complex-structure moduli correspond
to the deformations
\[
 \underbrace{x_a x_b x_c}_{35},\qquad
 \underbrace{(x_1+x_2)x_a x_b}_{21},\qquad
 \underbrace{x_1x_2x_a}_{7},
\]
where $a,b,c$ are distinct indices ranging from 3 to 9.
We distinguish two cases.\\

\noindent\emph{Missing index $x_9$.}
Since the orientifold does not exchange $x_9$ with
another variable, the preceding argument applies
without modification. Indeed, both monomials in an
invariant combination $(x_1+x_2)x_a x_b$ contain
the same power of $x_9$. The number of deformations that do not contain $x_9$ is
\[
 n_0=\binom{6}{3}+\binom{6}{2}+6=41,
\]
where the three contributions correspond to the
three groups of deformations displayed above.
Thus $n_1=63-41=22$, and \eqref{dimvacua} gives
\begin{equation}
 \dim_{\mathbb C}\mathcal V\geq41-22-1=18.
\end{equation}

\noindent\emph{Missing index $x_1$.}
By orientifold invariance, if $x_1$ is missing from
the flux, so is $x_2$. Indeed, the orientifold relates
the flux coefficients whose labels differ by the
exchange of $\ell_1$ and $\ell_2$.
We therefore allow only the 35 moduli in the first
group to vary. As before, the superpotential vanishes
identically on this subspace.

What about the F-term equations of the remaining
28 moduli? The selection rules for the two missing
indices require
\[
 q_1\equiv1\pmod{3},\qquad q_2\equiv1\pmod{3}.
\]
Since no product of the 35 deformation monomials
contains either $x_1$ or $x_2$, the monomial inserted
by differentiation must supply both variables.

It is important to realise that it is not sufficient
for both variables to occur in the deformation.
They must occur in the \emph{same monomial}.
Indeed, the selection rules apply to each monomial
separately. For example, in
\[
 (x_1+x_2)x_3x_4=x_1x_3x_4+x_2x_3x_4,
\]
the first monomial violates the selection rule for
$x_2$ and the second that for $x_1$.
Consequently, all 21 F-term equations associated
with the second group vanish identically.

Only the seven F-term equations associated with the
monomials $x_1x_2x_a$, with $a=3,\ldots,9$, remain
to be imposed, together with the axiodilaton equation.
We therefore obtain
\begin{equation}
 \dim_{\mathbb C}\mathcal V\geq35-7-1=27.
\end{equation}

We stress once more that these results hold to all
orders in the expansion of the flux superpotential
around the Fermat point, since the selection rules
used in our argument hold at arbitrary order.

It is instructive to contrast this result with the
Hessian analysis of \autoref{sec:stabilisation}. The number of massless
fields at quadratic order provides an \emph{upper bound}
on the dimension of the space of vacua, which need not
be saturated once higher-order terms are included.
Here, on the other hand, we have obtained a
\emph{lower bound} by counting the number of holomorphic
equations in a given number of complex variables.
Higher-order terms can modify these equations but
cannot increase their number.

\section{No-go for full moduli stabilisation in the $1^9$ model}
\label{sec:1^9}

Section~\ref{sec:missing-index} shows that a missing index
precludes complete moduli stabilisation in the standard swap
orientifold of the $1^9$ model at the Fermat point.
At this point with $\tau=\omega$, we now show that
flux quantisation and the tadpole bound
$N_{\rm flux}\leq 12$ force at least one of the nine
indices to be missing even before the orientifold projection. We first derive the constraints imposed by flux
quantisation. We then introduce a graphical representation
of the flux coefficients which allows us to combine these
constraints with the tadpole bound and prove the
no-go theorem.

\subsection{Constraints from flux quantisation}
\label{sec:fluxquant}

Let $\varpi=1-\omega$. Following flux quantisation \eqref{eq:quantisation}, flux periods of $G$ at $\tau=\omega$ lie in the Eisenstein integers
\begin{equation}
    \E = \{n + m \omega ~ , ~ (n,m) \in \Z^2\}~.
\end{equation}
Equation (3.11) of \cite{BRSSWW} gives the periods on the integral cycles:
\begin{equation}\label{period}
    \int_{\Gamma_{\mathbf n}}G = \frac{1}{3^8} \sum_{\boldsymbol\ell} A^{\boldsymbol\ell} \omega^{\mathbf n\cdot\boldsymbol\ell} \prod_{s=1}^9 (1-\omega^{\ell_s})\ \in\E.
\end{equation}
Although the third homology has rank 170,
all $2^9$ cycles with $n_s\in\{0,1\}$ are integral
cycles of the orbifold. Flux quantisation
applies to every integral cycle, irrespective of whether
these cycles are linearly independent. In the expansion
\begin{equation}
 G=F-\omega H=\sum_{\boldsymbol\ell}A^{\boldsymbol\ell}
 \Omega_{\boldsymbol\ell},
\end{equation}
each label $\bell$ has three entries equal to $2$
and six equal to $1$. We denote the positions of the three
$2$'s by $a<b<c$ and define
\begin{equation}\label{eq:defg}
 \begin{gathered}
  g_{abc}:=\frac{A^{\bell(a,b,c)}}{9},
  \qquad \Omega_{abc}:=\Omega_{\bell(a,b,c)}, \vspace{0.2cm} \\ 
  \bigl[\bell(a,b,c)\bigr]_s
  =1+\delta_{sa}+\delta_{sb}+\delta_{sc}.
 \end{gathered}
\end{equation}
With this normalisation, eqs.~(2.26) and (2.33)
of~\cite{BRSSWW} give
\begin{equation}\label{ai}
 N_{\rm flux}
 =\frac{1}{81}\sum_{\bell}|A^{\bell}|^2
 =\sum_{a<b<c}|g_{abc}|^2.
\end{equation}
The sum runs over all 84 triples,
including those related by the orientifold action. Equation \eqref{period} now reads
\begin{equation}\label{rephase}
P_{\mathbf n}:= -\omega^{-\sum_s n_s}\int_{\Gamma_{\mathbf n}}G
 =\frac{1}{\varpi^3}\sum_{a<b<c}
       g_{abc}\omega^{n_a+n_b+n_c}\ \in\E,
\end{equation}
where we define the rephased periods $P_{\mathbf n}$. 
Every $P_{\mathbf n}$ belongs to $\mathbb Z[\omega]$, since
the flux period is an Eisenstein integer and the rephasing
factor is a unit in this ring.

Fix an index $i$. Compare the two rephased periods
with $n_i=1$ and $n_i=0$, keeping all other entries
of $\mathbf n$ equal to zero. Only triples containing
$i$ contribute to the difference.
For example, choosing $i=1$ gives
\[
P_{100000000}-P_{000000000}
=\frac{\omega-1}{\varpi^3}
\sum_{\substack{a<b<c\\ 1\in\{a,b,c\}}}g_{abc}
=-\frac{1}{\varpi^2}
\sum_{\substack{a<b<c\\ 1\in\{a,b,c\}}}g_{abc}.
\]
The left-hand side is an Eisenstein integer, so
\[
\sum_{\substack{a<b<c\\ 1\in\{a,b,c\}}}g_{abc}
\in\varpi^2\mathbb Z[\omega].
\]
Taking differences in two distinct indices retains only
triples containing both indices. For example
\[
\begin{aligned}
&P_{110000000}-P_{100000000}-P_{010000000}+P_{000000000}\\
&\qquad=\frac{(\omega-1)^2}{\varpi^3}
\sum_{\substack{a<b<c\\ \{1,2\}\subset\{a,b,c\}}}g_{abc}
=\frac{1}{\varpi}
\sum_{\substack{a<b<c\\ \{1,2\}\subset\{a,b,c\}}}g_{abc},
\end{aligned}
\]
and therefore
\[
\sum_{\substack{a<b<c\\ \{1,2\}\subset\{a,b,c\}}}g_{abc}
\in\varpi\mathbb Z[\omega].
\]
With differences in three distinct indices, only the coefficient containing all three survives. For example
\[
\begin{aligned}
&P_{111000000}-P_{110000000}-P_{101000000}
-P_{011000000}\\
&\qquad
+P_{100000000}+P_{010000000}+P_{001000000}
-P_{000000000}\\
&\qquad=\frac{(\omega-1)^3}{\varpi^3}g_{123}
=-g_{123}.
\end{aligned}
\]
Thus $g_{123}\in\mathbb Z[\omega]$. Finally, setting all entries of $\mathbf n$ to zero gives
\[
P_{000000000}
=\frac{1}{\varpi^3}\sum_{a<b<c}g_{abc}
\in\mathbb Z[\omega].
\]
Repeating the argument for arbitrary indices gives
the following necessary conditions for flux quantisation:
\begin{align}
    g_{abc} & \in \Z[\omega] && (a<b<c), \label{eq:conditions1} \vspace{1cm} \\[1em]
    \sum_{a<b<c} g_{abc} & \in \varpi^3 \Z[\omega],  \label{eq:conditions2} \\
    \sum_{\substack{a<b<c\\ i\in\{a,b,c\}}}g_{abc} & \in\varpi^2\mathbb Z[\omega] && \text{for every fixed index }i, \label{eq:conditions3} \\
    \sum_{\substack{a<b<c \\ \{i,j\} \subset\{a,b,c\}}} g_{abc} & \in \varpi \Z[\omega] && \text{for every fixed pair } i<j. \label{eq:conditions4}
\end{align}
As shown in~\cite{BGWW} and subsequently used
in~\cite{BBS2023}, every nonzero flux coefficient
contributes at least one unit of charge to the tadpole.
In our conventions, this follows directly from
\eqref{ai} and \eqref{eq:conditions1}. Indeed, for $n,m\in\mathbb Z$,
\[
|n+m\omega|^2=n^2-nm+m^2
\]
is a positive integer unless $n=m=0$.

\subsection{Representative pictures of flux configurations}
\label{sec:picture}

The tadpole bound limits the number of nonzero
flux coefficients, while flux quantisation constrains
which of them can occur together. To make these
constraints more transparent, we associate a triangle
with each nonzero coefficient $g_{abc}$, identifying its three vertices with the indices
$a,b,c$ and assigning to it the weight $g_{abc}$. The sums
in (\ref{eq:conditions2})-(\ref{eq:conditions4}) then have a simple geometric
interpretation: they run over all triangles, those
sharing a given vertex, and those sharing a given
edge, respectively.

We identify vertices carrying the same label and edges
carrying the same pair of labels. The resulting collection
of triangles is called the \emph{flux support}. Note that
crossing edges do not create new vertices and that the
triangles need not form the boundary of a polyhedron.

For each coefficient $g_{abc}$, we write
\begin{equation}
  g_{abc}=r_{abc}+\varpi b_{abc},
  \qquad a<b<c,\qquad
  r_{abc}\in\{-1,0,1\},\qquad
  b_{abc}\in\mathbb Z[\omega].
  \label{eq:eucdivision}
\end{equation}
Since $\omega\equiv 1\pmod{\varpi}$ and
$\mathbb Z[\omega]/(\varpi)\simeq\mathbb Z/3\mathbb Z$,
the residue of an Eisenstein integer $n+m\omega$ is
obtained simply by reducing $n+m$ modulo three and
choosing its representative in $\{-1,0,1\}$.

To obtain the \emph{residue support}, we discard all
triangles with vanishing residue and replace the weight
of each remaining triangle by its residue. Therefore, a coefficient such as $g_{abc}=\varpi$ gives a triangle in the flux support but none in the residue support: a zero residue does not mean a zero coefficient. If every residue vanishes, the residue support is empty even if the flux is nonzero.

Fix an index $i$ and consider only those
triangles of the residue support that contain $i$.
For each such triangle, we draw the edge opposite
to $i$ and assign to it the residue of the triangle.
The resulting weighted graph is called the
\emph{link at $i$}. Two triangles sharing the edge $(i,a)$ thus give
two edges meeting at the vertex $a$ in the link.
Note that $i$ itself is not a vertex of its link.
If no triangle of the residue support contains $i$,
the link is empty.

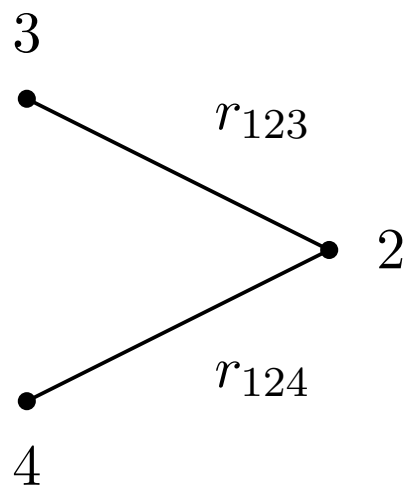
\begin{figure}[htbp!]
\centering
\begin{tikzpicture}[x=1cm,y=1cm, every node/.style={font=\normalsize}, line cap=round,line join=round]
    \coordinate (two) at (2,0);
    \coordinate (three) at (0,1);
    \coordinate (four) at (0,-1);
    \draw[line width=.7pt] (three)--(two)--(four);
    \foreach \v in {two,three,four}
    \fill (\v) circle (1.7pt);
    \node[right=5pt] at (two) {$2$};
    \node[above=5pt] at (three) {$3$};
    \node[below=5pt] at (four) {$4$};
    \path (three)--(two) node[midway,above right=3pt] {$r_{123}$};
    \path (two)--(four) node[midway,below right=3pt] {$r_{124}$};
\end{tikzpicture}
\caption{The link at $i=1$ for the two nonzero residues $r_{123}$ and $r_{124}$. The edges $(2,3)$ and $(2,4)$ share the single vertex $2$.}
\label{fig:link-two-edges}
\end{figure}

\begin{figure}[]
\centering
\begin{tikzpicture}[scale=.85,every node/.style={font=\small}]
\begin{scope}
\fill[blue!6] (-1.6,-1.6) rectangle (1.6,1.6);
\draw[thick] (-1.6,1.6)--(1.6,1.6)--(1.6,-1.6)--(-1.6,-1.6)--cycle;
\draw (0,0)--(-1.6,1.6) (0,0)--(1.6,1.6)
      (0,0)--(1.6,-1.6) (0,0)--(-1.6,-1.6);
\foreach \x/\y/\lab/\pos in {-1.6/1.6/a/above left,1.6/1.6/b/above right,
1.6/-1.6/c/below right,-1.6/-1.6/d/below left}
{\fill (\x,\y) circle (2pt); \node[\pos] at (\x,\y) {$\lab$};}
\fill (0,0) circle (2pt); \node[right] at (0,0) {$i$};
\node at (0,1.05) {$+1$};
\node at (1.02,0) {$-1$};
\node at (0,-1.05) {$+1$};
\node at (-1.02,0) {$-1$};
\node at (0,-2.5) {Four triples containing $i$};
\end{scope}
\draw[->,thick] (2.25,0)--(3.45,0);
\node[above] at (3,0) {fix $i$};
\begin{scope}[xshift=6cm]
\draw[thick] (-1.6,1.6)--(1.6,1.6)--(1.6,-1.6)--(-1.6,-1.6)--cycle;
\foreach \x/\y/\lab/\pos in {-1.6/1.6/a/above left,1.6/1.6/b/above right,
1.6/-1.6/c/below right,-1.6/-1.6/d/below left}
{\fill (\x,\y) circle (2pt); \node[\pos] at (\x,\y) {$\lab$};}
\node[above] at (0,1.6) {$+1$};
\node[right] at (1.6,0) {$-1$};
\node[below] at (0,-1.6) {$+1$};
\node[left] at (-1.6,0) {$-1$};
\node at (0,-2.5) {The link at $i$};
\end{scope}
\end{tikzpicture}
\caption{Fixing a flux index turns its triangles into a weighted graph. Each triangle gives its opposite edge with the same weight. This illustrates the construction; it is not a complete flux configuration.}
\label{fig:link}
\end{figure}
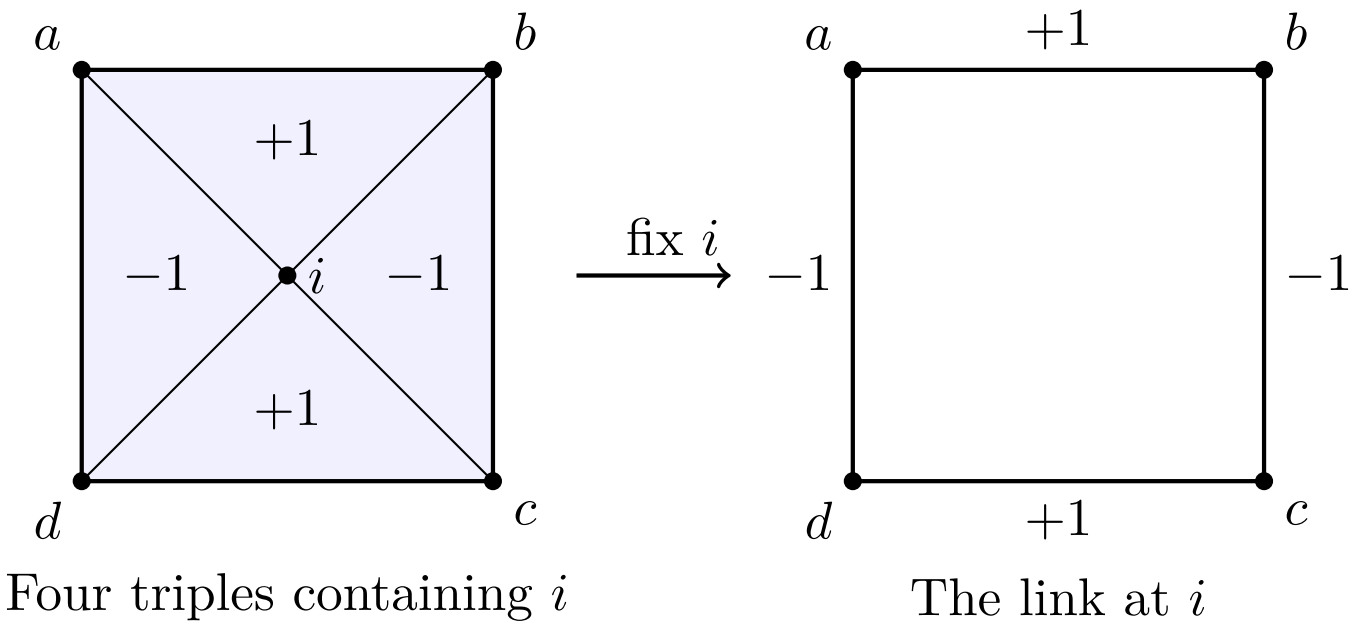

For example, at $i=1$, triangle $123$ gives edge $(2,3)$ with weight $r_{123}$, while triangle $124$ gives edge $(2,4)$ with weight $r_{124}$. The edges meet at the single vertex $2$, as in \autoref{fig:link-two-edges}. \autoref{fig:link} shows the same construction with four triangles. These are illustrations of the drawing rule, not complete flux backgrounds.

Below, we provide three examples to show how to apply the rules. The first two have nonempty residue supports of different shapes; the third has an empty residue support despite its nonzero flux.\\

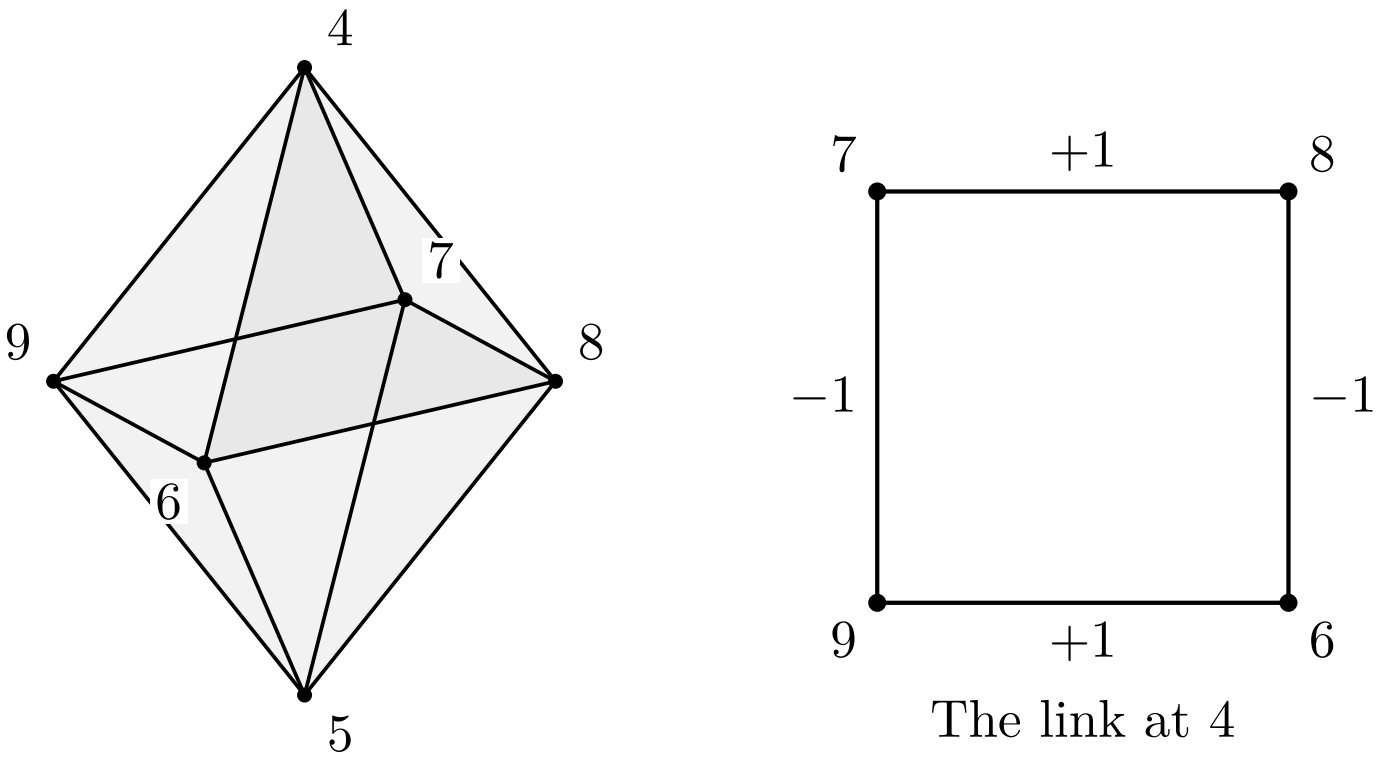
\begin{figure}[htbp]
\centering
\begin{tikzpicture}[scale=0.83,every node/.style={font=\small},line cap=round,line join=round]
\coordinate (v4) at (0,2.5);
\coordinate (v5) at (0,-2.5);
\coordinate (v9) at (-2,0);
\coordinate (v6) at (-0.8,-0.65);
\coordinate (v8) at (2,0);
\coordinate (v7) at (0.8,0.65);
\fill[black!9] (v7)--(v8)--(v5)--cycle;
\fill[black!5] (v6)--(v8)--(v5)--cycle;
\fill[black!9] (v9)--(v6)--(v5)--cycle;
\fill[black!5] (v9)--(v7)--(v5)--cycle;
\fill[black!9] (v4)--(v6)--(v8)--cycle;
\fill[black!5] (v4)--(v7)--(v8)--cycle;
\fill[black!9] (v4)--(v9)--(v7)--cycle;
\fill[black!5] (v4)--(v9)--(v6)--cycle;
\draw[line width=.7pt] (v4)--(v9);
\draw[line width=.7pt] (v4)--(v6);
\draw[line width=.7pt] (v4)--(v7);
\draw[line width=.7pt] (v4)--(v8);
\draw[line width=.7pt] (v9)--(v6);
\draw[line width=.7pt] (v9)--(v7);
\draw[line width=.7pt] (v9)--(v5);
\draw[line width=.7pt] (v6)--(v8);
\draw[line width=.7pt] (v6)--(v5);
\draw[line width=.7pt] (v7)--(v8);
\draw[line width=.7pt] (v7)--(v5);
\draw[line width=.7pt] (v8)--(v5);
\fill (v4) circle (1.7pt);\node[fill=white,inner sep=1pt,above right=3pt] at (v4) {$4$};
\fill (v5) circle (1.7pt);\node[fill=white,inner sep=1pt,below right=3pt] at (v5) {$5$};
\fill (v9) circle (1.7pt);\node[fill=white,inner sep=1pt,above left=3pt] at (v9) {$9$};
\fill (v6) circle (1.7pt);\node[fill=white,inner sep=1pt,below left=3pt] at (v6) {$6$};
\fill (v8) circle (1.7pt);\node[fill=white,inner sep=1pt,above right=3pt] at (v8) {$8$};
\fill (v7) circle (1.7pt);\node[fill=white,inner sep=1pt,above right=3pt] at (v7) {$7$};
\end{tikzpicture}
\hspace{.8cm}
\begin{tikzpicture}[scale=.85,every node/.style={font=\small}]
\draw[thick] (-1.6,1.6)--(1.6,1.6)--(1.6,-1.6)--(-1.6,-1.6)--cycle;
\foreach \x/\y/\lab/\pos in {
-1.6/1.6/7/above left,
1.6/1.6/8/above right,
1.6/-1.6/6/below right,
-1.6/-1.6/9/below left}
{\fill (\x,\y) circle (2pt);
\node[\pos] at (\x,\y) {$\lab$};}
\node[above] at (0,1.6) {$+1$};
\node[right] at (1.6,0) {$-1$};
\node[below] at (0,-1.6) {$+1$};
\node[left] at (-1.6,0) {$-1$};
\node at (0,-2.5) {The link at $4$};
\end{tikzpicture}
\caption{The eight triangles form an octahedron on
indices $4,5,6,7,8,9$ (left). The link at $4$ is a
square with alternating weights (right). Vertex $5$
is absent from the link since no triangle contains
both $4$ and $5$.}
\label{fig:published-octahedron}
\end{figure}

\noindent\emph{Tadpole 8: an octahedron.}
Consider the following flux, obtained from
(3.10) of \cite{BRSSWW}:
\begin{equation}
    G = 9 \qty(-\Omega_{468} + \Omega_{469} + \Omega_{478} - \Omega_{479} + \Omega_{568} - \Omega_{569} - \Omega_{578} + \Omega_{579}),
    \label{eq:octahedron}
\end{equation}
where we may write $\Omega_{abc}:=\Omega_{\bell(a,b,c)}$ throughout this section. The residues $r_{abc}$ of the coefficients $g_{abc}$ are given by the relative signs. The tadpole charge of this configuration is 8. Here the flux and residue supports coincide and they are represented in \autoref{fig:published-octahedron}. Every vertex belongs to four triangles and has a square link.

\begin{figure}[htbp]
\centering
\begin{tikzpicture}[scale=0.87,every node/.style={font=\small},line cap=round,line join=round]
\coordinate (v7) at (-1,-0.6);
\coordinate (v9) at (1,-0.6);
\coordinate (v6) at (1,0.6);
\coordinate (v8) at (-1,0.6);
\coordinate (v5) at (0,2.4);
\fill[black!9] (v5)--(v7)--(v9)--cycle;
\fill[black!5] (v5)--(v7)--(v8)--cycle;
\fill[black!5] (v5)--(v6)--(v9)--cycle;
\fill[black!9] (v5)--(v6)--(v8)--cycle;
\draw[line width=.7pt] (v5)--(v6);
\draw[line width=.7pt] (v5)--(v7);
\draw[line width=.7pt] (v5)--(v8);
\draw[line width=.7pt] (v5)--(v9);
\draw[line width=.7pt] (v6)--(v8);
\draw[line width=.7pt] (v6)--(v9);
\draw[line width=.7pt] (v7)--(v8);
\draw[line width=.7pt] (v7)--(v9);
\fill (v7) circle (1.7pt);\node[fill=white,inner sep=1pt,below left=3pt] at (v7) {$ 7 $};
\fill (v9) circle (1.7pt);\node[fill=white,inner sep=1pt,below right=3pt] at (v9) {$ 9 $};
\fill (v6) circle (1.7pt);\node[fill=white,inner sep=1pt,above right=3pt] at (v6) {$ 6 $};
\fill (v8) circle (1.7pt);\node[fill=white,inner sep=1pt,above left=3pt] at (v8) {$ 8 $};
\fill (v5) circle (1.7pt);\node[fill=white,inner sep=1pt,above right=3pt] at (v5) {$ 5 $};
\end{tikzpicture}
\hspace{.3cm}\begin{tikzpicture}[scale=0.87,every node/.style={font=\small},line cap=round,line join=round]
\coordinate (v7) at (-1,-0.6);
\coordinate (v9) at (1,-0.6);
\coordinate (v6) at (1,0.6);
\coordinate (v8) at (-1,0.6);
\coordinate (v2) at (0,2.4);
\fill[black!9] (v2)--(v7)--(v9)--cycle;
\fill[black!5] (v2)--(v7)--(v8)--cycle;
\fill[black!5] (v2)--(v6)--(v9)--cycle;
\fill[black!9] (v2)--(v6)--(v8)--cycle;
\draw[line width=.7pt] (v2)--(v6);
\draw[line width=.7pt] (v2)--(v7);
\draw[line width=.7pt] (v2)--(v8);
\draw[line width=.7pt] (v2)--(v9);
\draw[line width=.7pt] (v6)--(v8);
\draw[line width=.7pt] (v6)--(v9);
\draw[line width=.7pt] (v7)--(v8);
\draw[line width=.7pt] (v7)--(v9);
\fill (v7) circle (1.7pt);\node[fill=white,inner sep=1pt,below left=3pt] at (v7) {$ 7 $};
\fill (v9) circle (1.7pt);\node[fill=white,inner sep=1pt,below right=3pt] at (v9) {$ 9 $};
\fill (v6) circle (1.7pt);\node[fill=white,inner sep=1pt,above right=3pt] at (v6) {$ 6 $};
\fill (v8) circle (1.7pt);\node[fill=white,inner sep=1pt,above left=3pt] at (v8) {$ 8 $};
\fill (v2) circle (1.7pt);\node[fill=white,inner sep=1pt,above right=3pt] at (v2) {$ 2 $};
\end{tikzpicture}
\hspace{.3cm}\begin{tikzpicture}[scale=0.87,every node/.style={font=\small},line cap=round,line join=round]
\coordinate (v7) at (-1,-0.6);
\coordinate (v9) at (1,-0.6);
\coordinate (v6) at (1,0.6);
\coordinate (v8) at (-1,0.6);
\coordinate (v1) at (0,2.4);
\fill[black!9] (v1)--(v7)--(v9)--cycle;
\fill[black!5] (v1)--(v7)--(v8)--cycle;
\fill[black!5] (v1)--(v6)--(v9)--cycle;
\fill[black!9] (v1)--(v6)--(v8)--cycle;
\draw[line width=.7pt] (v1)--(v6);
\draw[line width=.7pt] (v1)--(v7);
\draw[line width=.7pt] (v1)--(v8);
\draw[line width=.7pt] (v1)--(v9);
\draw[line width=.7pt] (v6)--(v8);
\draw[line width=.7pt] (v6)--(v9);
\draw[line width=.7pt] (v7)--(v8);
\draw[line width=.7pt] (v7)--(v9);
\fill (v7) circle (1.7pt);\node[fill=white,inner sep=1pt,below left=3pt] at (v7) {$ 7 $};
\fill (v9) circle (1.7pt);\node[fill=white,inner sep=1pt,below right=3pt] at (v9) {$ 9 $};
\fill (v6) circle (1.7pt);\node[fill=white,inner sep=1pt,above right=3pt] at (v6) {$ 6 $};
\fill (v8) circle (1.7pt);\node[fill=white,inner sep=1pt,above left=3pt] at (v8) {$ 8 $};
\fill (v1) circle (1.7pt);\node[fill=white,inner sep=1pt,above right=3pt] at (v1) {$ 1 $};
\end{tikzpicture} \hspace{1cm}
\begin{tikzpicture}[scale=0.8,every node/.style={font=\small},line cap=round]
\coordinate (v5) at (0,3.6);
\coordinate (v2) at (0,1.8);
\coordinate (v1) at (0,0);
\coordinate (v9) at (3,3);
\coordinate (v8) at (3,0.6);
\draw[line width=.9pt] (v1)--node[pos=.25,fill=white,inner sep=1.5pt] {$ -1 $} (v9);
\draw[line width=.9pt] (v1)--node[pos=.25,fill=white,inner sep=1.5pt] {$ +1 $} (v8);
\draw[line width=.9pt] (v2)--node[pos=.25,fill=white,inner sep=1.5pt] {$ -1 $} (v9);
\draw[line width=.9pt] (v2)--node[pos=.25,fill=white,inner sep=1.5pt] {$ +1 $} (v8);
\draw[line width=.9pt] (v5)--node[pos=.25,fill=white,inner sep=1.5pt] {$ -1 $} (v9);
\draw[line width=.9pt] (v5)--node[pos=.25,fill=white,inner sep=1.5pt] {$ +1 $} (v8);
\fill (v5) circle (1.7pt);\node[above left=3pt] at (v5) {$ 5 $};
\fill (v2) circle (1.7pt);\node[above left=3pt] at (v2) {$ 2 $};
\fill (v1) circle (1.7pt);\node[above left=3pt] at (v1) {$ 1 $};
\fill (v9) circle (1.7pt);\node[above right=3pt] at (v9) {$ 9 $};
\fill (v8) circle (1.7pt);\node[above right=3pt] at (v8) {$ 8 $};
\end{tikzpicture}

\caption{The seven-index, tadpole-12 support (left). Identify the three copies of the base square carrying the same labels. The three drawings on the left then give three cones over one square, not three disjoint components. Every apex has a square link. However, in the link at $7$ (right), each of $5,2,1$ is joined to both $9$ and $8$. Each base-square edge belongs to three triangles, so this residue support is not a polyhedron boundary.}
\label{fig:published-seven-indices}
\end{figure}
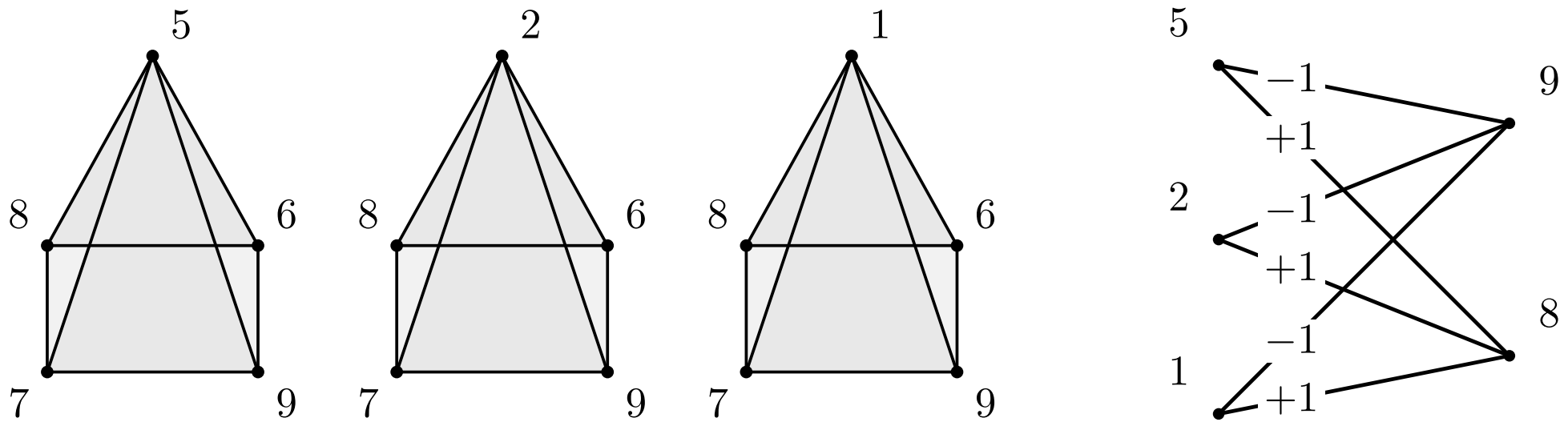

\noindent\emph{Tadpole 12: a shape that is not an octahedron.} As a second example, consider the flux given in equation
(4.22) of \cite{BRSSWW}, which involves seven indices,
\begin{equation}
\begin{aligned}
    G_7 = 9\Big[&
    -\Omega_{579} + \Omega_{578} + \Omega_{569} - \Omega_{568} \\
    &+ \omega\qty(-\Omega_{279} + \Omega_{278}
    + \Omega_{269} - \Omega_{268}) \\
    &+ \omega\qty(-\Omega_{179} + \Omega_{178}
    + \Omega_{169} - \Omega_{168})\Big].
\end{aligned}
\label{eq:notoctahedron}
\end{equation}
All twelve nonzero coefficients $g_{abc}$ have unit norm, so
$\Nflux=12$. The flux support consists of three cones over the
same square $7968$, with apices $5$, $2$ and $1$. Since
$\omega\equiv 1\pmod{\varpi}$, the three cones have identical
residue signs. The flux and residue supports contain the same triangles.
The link at each apex is a square. Each vertex of the base,
however, belongs to two triangles in each of the three cones,
so its link has six edges. Thus the residue support is not
an octahedron. The residue support and the link at $7$ are
shown in \autoref{fig:published-seven-indices}.

\FloatBarrier

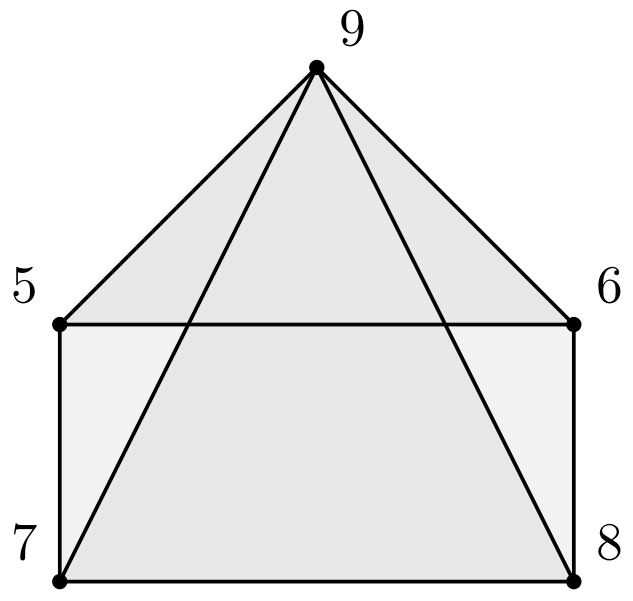
\begin{figure}[htbp]
\centering
\begin{tikzpicture}[scale=0.85,every node/.style={font=\small},line cap=round,line join=round]
\coordinate (v7) at (-2,-1);
\coordinate (v8) at (2,-1);
\coordinate (v6) at (2,1);
\coordinate (v5) at (-2,1);
\coordinate (v9) at (0,3);
\fill[black!9] (v7)--(v8)--(v9)--cycle;
\fill[black!5] (v6)--(v8)--(v9)--cycle;
\fill[black!5] (v5)--(v7)--(v9)--cycle;
\fill[black!9] (v5)--(v6)--(v9)--cycle;
\draw[line width=.7pt] (v5)--(v6);
\draw[line width=.7pt] (v5)--(v7);
\draw[line width=.7pt] (v5)--(v9);
\draw[line width=.7pt] (v6)--(v8);
\draw[line width=.7pt] (v6)--(v9);
\draw[line width=.7pt] (v7)--(v8);
\draw[line width=.7pt] (v7)--(v9);
\draw[line width=.7pt] (v8)--(v9);
\fill (v7) circle (1.7pt);\node[fill=white,inner sep=1pt,above left=3pt] at (v7) {$ 7 $};
\fill (v8) circle (1.7pt);\node[fill=white,inner sep=1pt,above right=3pt] at (v8) {$ 8 $};
\fill (v6) circle (1.7pt);\node[fill=white,inner sep=1pt,above right=3pt] at (v6) {$ 6 $};
\fill (v5) circle (1.7pt);\node[fill=white,inner sep=1pt,above left=3pt] at (v5) {$ 5 $};
\fill (v9) circle (1.7pt);\node[fill=white,inner sep=1pt,above right=3pt] at (v9) {$ 9 $};
\end{tikzpicture}
\caption{The four triangles in the flux support of
\eqref{eq:zerores} form a cone with apex $9$ over the square
$7865$. The corresponding coefficients $g_{abc}=\pm\omega\varpi$
all vanish modulo $\varpi$, so the residue support is empty
even though the flux is nonzero.}
\label{fig:published-zero-residues}
\end{figure}

\noindent\emph{Tadpole 12 with all residues zero.} Finally, consider the first solution in equations (3.16a,b)
of \cite{BRSSWW} with $p=0$,
\begin{equation}
    G = 9i\sqrt{3} ~ \qty(-\Omega_{789} + \Omega_{689}
    + \Omega_{579} - \Omega_{569}).
    \label{eq:zerores}
\end{equation}
Since $i\sqrt{3}=\omega\varpi$, the only nonzero coefficients are
\[
    g_{789} = g_{569} = -\omega\varpi, \qquad
    g_{689} = g_{579} = +\omega\varpi.
\]
Each has squared norm 3, so $\Nflux=12$. However, all four
coefficients are divisible by $\varpi$, and hence all residues
vanish. The flux support consists of the four triangles shown
in \autoref{fig:published-zero-residues}, while the residue support is empty.

\subsection{Tadpole bound implies a missing index}
\label{sec:no-go-1^9}

We first use flux quantisation to show that a nonempty
residue support, as defined in \autoref{sec:picture}, contains
at least eight triangles. We then show that the tadpole bound
$\Nflux\leq 12$ forces at least one of the nine indices to be
absent from the flux support, regardless of whether the residual support is empty or not. By the results of
\autoref{sec:missing-index}, this rules out full moduli
stabilisation in supersymmetric Minkowski vacua at the Fermat
point of the $1^9$ model with $\tau=\omega$.

\subsubsection{Consequences of flux quantisation on the flux and residue supports}
\label{sec:fluxquantconstraints}

Substituting (4.11) into (4.10) and reducing modulo
$\varpi$, we obtain the following \emph{balance equations}
for the residues $r_{abc}$:

\begin{equation}\label{eq:pairbalance}
    \sum_{\substack{a<b<c \\ \{i,j\} \subset \{a,b,c\}}}r_{abc} = 0 ~ \mathrm{mod} ~ 3, \qquad\text{for every fixed pair }i<j.
\end{equation}
For a fixed edge $(i,j)$, the residues of all triangles
containing that edge must add to zero modulo three. This does
not require cancellation in pairs. For example, the three
triangles sharing the edge $(7,9)$ in
\autoref{fig:published-seven-indices} give
\[
    r_{179}+r_{279}+r_{579}=-3\equiv 0\pmod{3}.
\]
In the link at $i$, the triangles containing the edge $(i,j)$
correspond precisely to the edges meeting at $j$. Thus, at
every vertex of the link, the sum of the incident edge weights
must vanish modulo three.



There are no edges from a vertex to itself, because the three indices of a triangle are distinct. Additionally, two link edges cannot join the same pair of vertices, as they would come from the same triangle. Thus the link satisfies the properties of a \emph{simple graph}.

\begin{figure}[htbp!]
\centering
\begin{tikzpicture}[scale=0.85,x=1cm,y=1cm,
 every node/.style={font=\normalsize},
 line cap=round,line join=round]
\coordinate (one) at (-2,0);
\coordinate (two) at (2,0);
\coordinate (three) at (0,2);
\coordinate (four) at (0,-2);
\fill[black!5] (one)--(two)--(three)--cycle;
\fill[black!5] (one)--(two)--(four)--cycle;
\draw[line width=.7pt] (one)--(three)--(two)
                      (one)--(four)--(two);
\draw[line width=1.5pt] (one)--(two);
\foreach \v in {one,two,three,four}
  \fill (\v) circle (1.7pt);
\node[left=5pt] at (one) {$1$};
\node[right=5pt] at (two) {$2$};
\node[above=5pt] at (three) {$3$};
\node[below=5pt] at (four) {$4$};
\node at (0,.72) {$r_{123}=+1$};
\node at (0,-.72) {$r_{124}=-1$};
\end{tikzpicture}
\hspace{1cm}
\begin{tikzpicture}[scale=0.85,x=1cm,y=1cm, every node/.style={font=\normalsize}, line cap=round,line join=round]
    \coordinate (two) at (2,0);
    \coordinate (three) at (0,2);
    \coordinate (four) at (0,-2);
    \draw[line width=.7pt] (three)--(two)--(four);
    \foreach \v in {two,three,four}
    \fill (\v) circle (1.7pt);
    \node[right=5pt] at (two) {$2$};
    \node[above=5pt] at (three) {$3$};
    \node[below=5pt] at (four) {$4$};
    \path (three)--(two) node[midway,above right=3pt] {$+1$};
    \path (two)--(four) node[midway,below right=3pt] {$-1$};
\end{tikzpicture}
\caption{Residue triangles sharing the fixed edge $(1,2)$, drawn with a heavier line. In this example $r_{123}=+1$, $r_{124}=-1$, and $r_{125} = ... = r_{129} = 0$, so the weights at this edge sum to $0 ~ \mathrm{mod} ~ 3$.}
\label{fig:pair-example}
\end{figure}
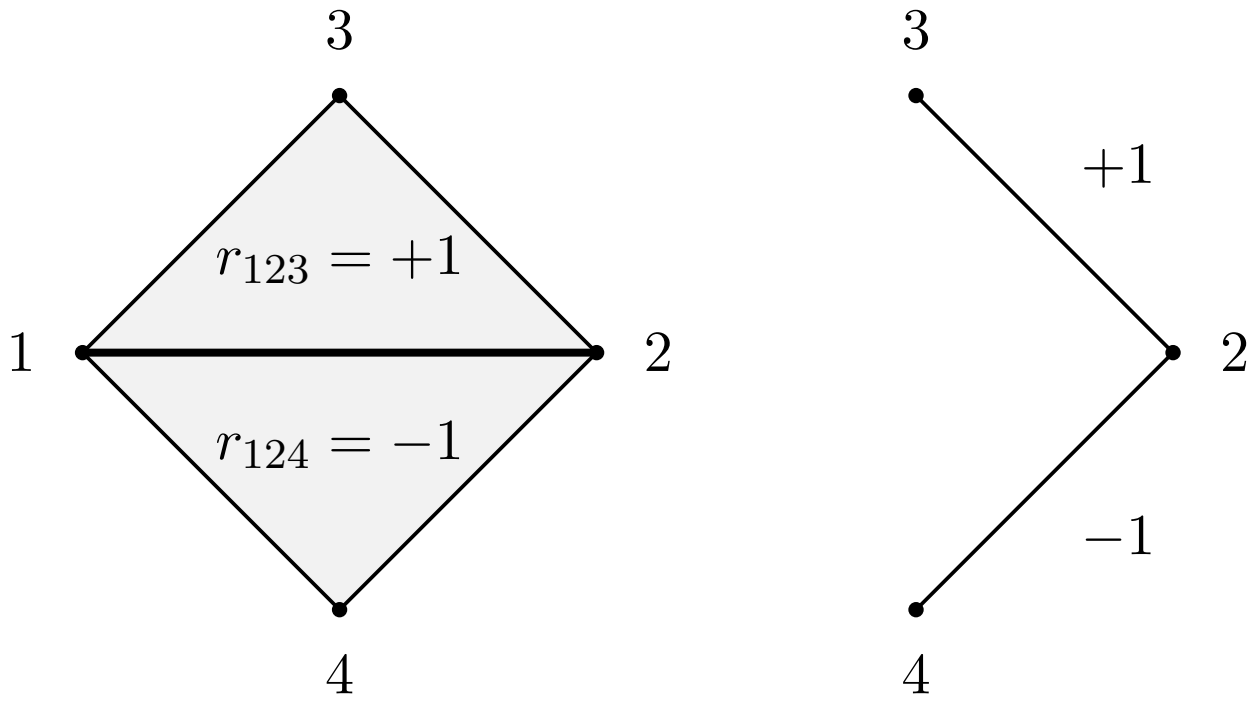

\autoref{fig:pair-example} illustrates the balance equation for one pair of indices, on the residue support as well as on the link at 1. Note that this is not a complete representation of a graph satisfying the balance equations, since the vertices 3 and 4 do not have their respective connecting edges' weights balanced. The graph would need other edges, and the flux support other triangles, to satisfy \eqref{eq:pairbalance}.

\FloatBarrier

\paragraph{Minimum number of edges in a nonempty link}
At each vertex of a nonempty link, at least two edges
must meet, since a single weight $+1$ or $-1$ cannot satisfy
the balance equation. If the link had at most three edges,
it could therefore have at most three vertices. Since there
is at most one edge between any two vertices and no edge
joins a vertex to itself, the only possibility is a triangle.
Denoting its edge weights by $u,v,w$, the balance equations give

\begin{equation}
    u+w=0, \qquad u+v=0, \qquad v+w=0 \quad\text{in } ~ \Z_3.
\end{equation}
In $\Z_3$, this implies
\[u=v=w=0 ~ \mathrm{mod} ~ 3,\]
contrary to the assumption that all three edge weights are non-zero modulo three. Thus a non-zero link needs at least four edges.

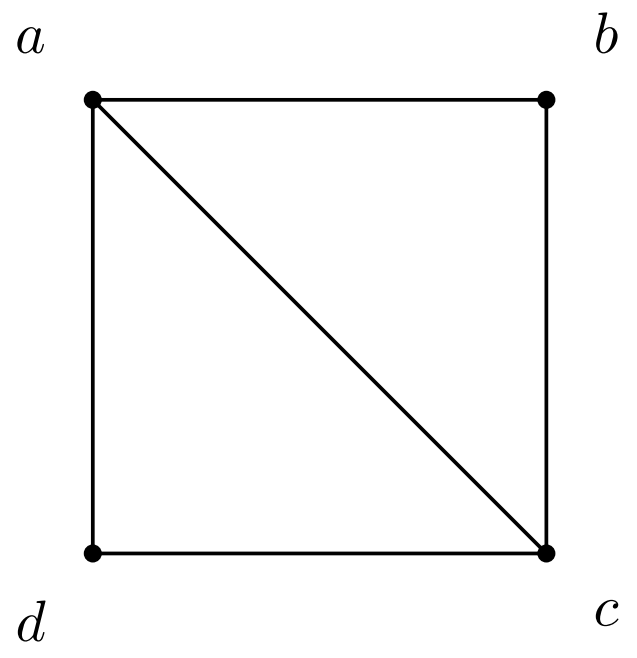
\begin{figure}[H]
\centering
\begin{tikzpicture}[x=1cm,y=1cm,
 every node/.style={font=\normalsize},
 line cap=round,line join=round]
\coordinate (a) at (-1.5,1.5);
\coordinate (b) at (1.5,1.5);
\coordinate (c) at (1.5,-1.5);
\coordinate (d) at (-1.5,-1.5);

\draw[line width=.7pt] (a)--(b)--(c)--(d)--cycle;
\draw[line width=.7pt] (a)--(c);

\foreach \v in {a,b,c,d}
  \fill (\v) circle (1.7pt);

\node[above left=5pt] at (a) {$a$};
\node[above right=5pt] at (b) {$b$};
\node[below right=5pt] at (c) {$c$};
\node[below left=5pt] at (d) {$d$};
\end{tikzpicture}
\caption{A possible graph on four vertices with five edges:
a square with one diagonal. We will show that this graph cannot be a link with nonzero edge weights satisfying the balance equations modulo three.}
\label{fig:five-edge-link}
\end{figure}

A simple graph with four edges requires at least four vertices.
On the other hand, since at least two edges meet at each
vertex, the eight endpoints of the four edges account for
at most four vertices. There are therefore exactly four
vertices, with precisely two edges meeting at each. They
form a square, and the balance equations require the weights
to alternate between $+1$ and $-1$, as illustrated in \autoref{fig:link}.
\paragraph{Links on four vertices}
We also need to consider links that use exactly four vertices but may have more than four edges. One such example is given in \autoref{fig:five-edge-link}.

Label the vertices $a,b,c,d$ and denote the six possible edge weights by $w_{ab},\ldots,w_{cd}$.
We assign weight zero to each absent edge. For example,
$w_{ab}=0$ if the vertices $a$ and $b$ are not connected
by an edge. The balance equations at the four vertices,
understood modulo three, are
\begin{equation}\label{fourbalance}
    \begin{aligned}
        w_{ab}+w_{ac}+w_{ad}&=0,&
        w_{ab}+w_{bc}+w_{bd}&=0,\\
        w_{ac}+w_{bc}+w_{cd}&=0,&
        w_{ad}+w_{bd}+w_{cd}&=0
    \end{aligned}
\end{equation}
Adding the equations at $a$ and $b$ and subtracting those
at $c$ and $d$ gives
\[
    2(w_{ab}-w_{cd})=0 \pmod{3}.
\]
Since $2$ is invertible modulo three, we conclude that
$w_{ab}=w_{cd}$. Repeating the argument for the other
two pairings, we obtain
\begin{equation}
    w_{ab}=w_{cd}, \qquad w_{ac}=w_{bd}, \qquad w_{ad}=w_{bc}.
\end{equation}
Let these three common values be $x,y,z$. Any vertex equation now reads
\[x+y+z=0~\mathrm{mod}~3 \]
Each nonzero value among $x,y,z$ contributes a pair of opposite edges. The possible cases are the following

\begin{enumerate} 
    \item If exactly one value is non-zero, the equation cannot hold.
    \item If exactly two values are nonzero, they must be negatives of each other: up to permutation, $(x,y,z)=(1,-1,0)$. The link then has four edges forming a square, with alternating weights.
    \label{en:fouredges}
    \item If all three values are nonzero, each is either $1$ or $-1$. Their sum vanishes modulo three precisely when they are all equal. Thus $(x,y,z)=(1,1,1)$ or $(-1,-1,-1)$. The link then has all six edges, with the same weight on every edge.
    \label{en:sixedges}
    \item The remaining solution, $(x,y,z)=(0,0,0)$, gives an empty graph.
\end{enumerate}

Consequently, a nonempty link on four vertices has either four or six edges. In particular, its number of edges is even. This evenness will exclude one small case in the triangle count.

\paragraph{A nonempty residue support has at least eight triangles}
\label{sec:minimum-residue-support}

Suppose the residue support is nonempty. Let $m$ be the number of triangles in the residue support and $v$ the number of distinct vertices. We will first show that $m\geq7$, and then exclude $m=7$.

Count how often the indices occur in the $m$ triangles.
Each triangle contributes three appearances. Each of the
$v$ distinct indices occurs at least four times, once for
each edge in its link. Hence
\begin{equation}\label{eq:count}
    3m \geq 4v.
\end{equation}
A simple graph with at least four edges requires at least
four vertices. Together with the index defining the link,
this gives $v\geq 5$, so $3m\geq 20$ and hence $m\geq 7$.

If $m=7$, then $4v\leq 21$, forcing $v=5$. Each link
therefore has exactly four vertices and hence either four
or six edges. Every index would thus occur an even number
of times, yet the total number of appearances is
$3m=21$. This contradiction establishes that $m\geq 8$.

\subsubsection{Constraints coming from the tadpole bound}
\label{sec:Constraints coming from the tadpole bound}

We now distinguish two cases, according to whether the
residue support is empty or nonempty.

\paragraph{Empty residue support}\label{sec:zero-residues}
Suppose every residue vanishes. Each nonzero coefficient is then divisible by $\varpi$ and contributes at least three units of charge, since $|\varpi|^2 = 3$. Since $\Nflux \leq 12$, the flux support contains at most four triangles.

First suppose an index $i$ occurs in exactly one triangle. The sum of coefficients containing $i$ then consists of a single coefficient. By \eqref{eq:conditions3}, that coefficient must be divisible by $\varpi^2$ and therefore contributes at least nine units of charge, because $|\varpi^2|^2 = 9$. The remaining budget allows at most one additional triangle. Together, these two triangles use at most six indices.

If no index occurs exactly once, every index present occurs in at least two triangles. There are at most four triangles, each containing three indices, giving at most twelve appearances of indices in total. Since each distinct index appears at least twice, at most six distinct indices can occur. The example \eqref{eq:zerores} is an instance of this second case.

In either of these two cases, at least three of the nine indices are absent from the flux support.

\paragraph{Nonempty residue support}
Suppose the residue support contains all nine vertices, so $v=9$. Besides, each of the $m$ triangles contributes at least one unit of charge, so $m\leq\Nflux\leq12$. Combined with \eqref{eq:count}, we have
\[36 \leq 3m \leq 3 \Nflux \leq 36,\]
so $m=12$. These twelve triangles have $12\times3=36$ vertex incidences. Each of the nine distinct vertices is counted at least four times, and since $9\times4=36$, each must be counted exactly four times. Thus every vertex belongs to exactly four triangles, and its link is a square, as established in \ref{sec:fluxquantconstraints}.

First notice that every edge $ab$ in the residue support belongs to exactly two triangles. Indeed, the link at $a$ is a square, so $b$ is connected by exactly two edges, which corresponds to triangles in the residue support.

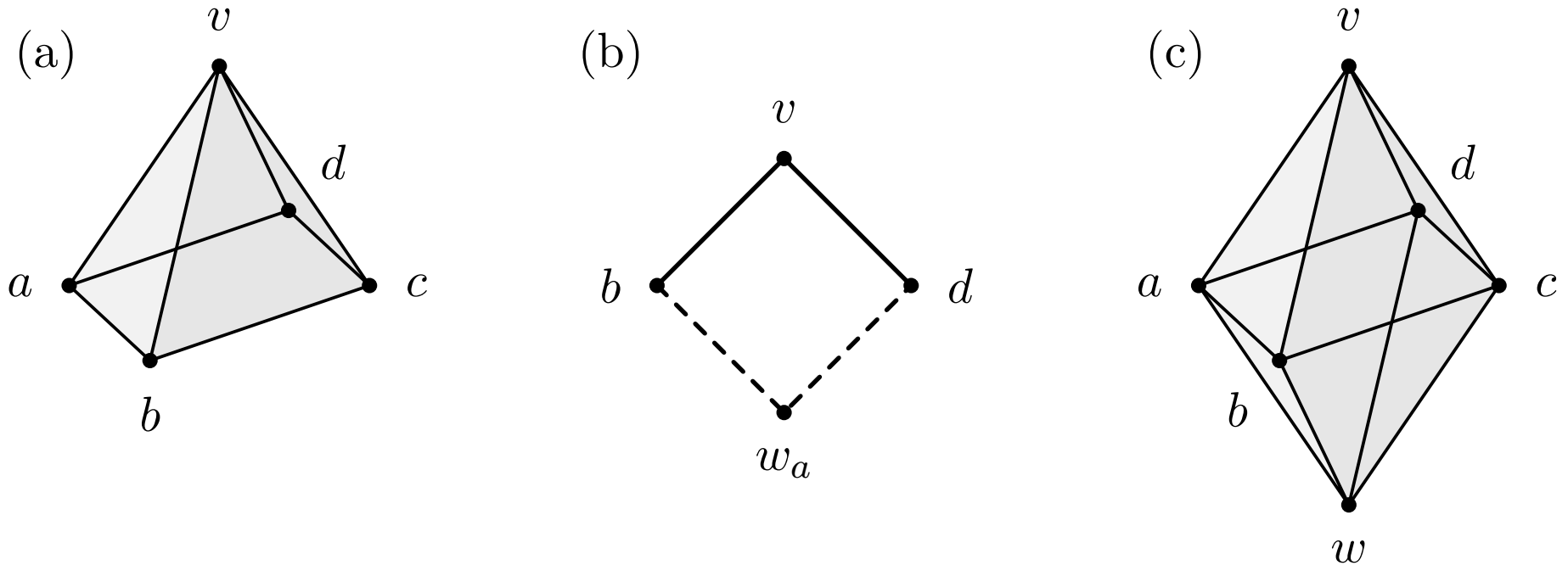
\begin{figure}[htbp]
\centering
\begin{tikzpicture}[
 x=.9cm,y=.9cm,
 every node/.style={font=\normalsize},
 line cap=round,line join=round,
 line width=.7pt]

\begin{scope}
 \coordinate (a) at (-1.3,0);
 \coordinate (b) at (-.6,-.65);
 \coordinate (c) at (1.3,0);
 \coordinate (d) at (.6,.65);
 \coordinate (v) at (0,1.9);

 \fill[black!5] (v)--(a)--(b)--cycle;
 \fill[black!10] (v)--(b)--(c)--cycle;

 \draw (a)--(b)--(c)--(d)--cycle;
 \draw (v)--(a) (v)--(b) (v)--(c) (v)--(d);

 \foreach \p in {a,b,c,d,v}
   \fill (\p) circle (1.7pt);

 \node[left=4pt] at (a) {$a$};
 \node[below=4pt] at (b) {$b$};
 \node[right=4pt] at (c) {$c$};
 \node[above right=3pt] at (d) {$d$};
 \node[above=4pt] at (v) {$v$};

 \node at (-1.5,2) {(a)};
\end{scope}

\begin{scope}[xshift=4.4cm]
 \coordinate (b) at (-1.1,0);
 \coordinate (v) at (0,1.1);
 \coordinate (d) at (1.1,0);
 \coordinate (wa) at (0,-1.1);

 \draw[line width=1pt] (b)--(v)--(d);

 \draw[dashed,line width=1pt] (b)--(wa)--(d);

 \foreach \p in {b,v,d,wa}
   \fill (\p) circle (1.7pt);

 \node[left=4pt] at (b) {$b$};
 \node[above=4pt] at (v) {$v$};
 \node[right=4pt] at (d) {$d$};
 \node[below=4pt] at (wa) {$w_a$};

 \node at (-1.5,2) {(b)};
\end{scope}

\begin{scope}[xshift=8.8cm]
 \coordinate (a) at (-1.3,0);
 \coordinate (b) at (-.6,-.65);
 \coordinate (c) at (1.3,0);
 \coordinate (d) at (.6,.65);
 \coordinate (v) at (0,1.9);
 \coordinate (w) at (0,-1.9);

 \fill[black!5] (v)--(a)--(b)--cycle;
 \fill[black!10] (v)--(b)--(c)--cycle;
 \fill[black!5] (w)--(a)--(b)--cycle;
 \fill[black!10] (w)--(b)--(c)--cycle;

 \draw (a)--(b)--(c)--(d)--cycle;
 \draw (v)--(a) (v)--(b) (v)--(c) (v)--(d);
 \draw (w)--(a) (w)--(b) (w)--(c) (w)--(d);

 \foreach \p in {a,b,c,d,v,w}
   \fill (\p) circle (1.7pt);

 \node[left=4pt] at (a) {$a$};
 \node[below left=3pt] at (b) {$b$};
 \node[right=4pt] at (c) {$c$};
 \node[above right=3pt] at (d) {$d$};
 \node[above=4pt] at (v) {$v$};
 \node[below=4pt] at (w) {$w$};

 \node at (-1.5,2)
   {(c)};
\end{scope}
\end{tikzpicture}
\caption{How square links force an octahedron. (a) The four triangles containing $v$ form a pyramid with square rim $abcd$. (b) In the link at $a$, the triangles $vab$ and $vda$ give the solid edges $bv$ and $vd$. The dashed edges complete the square and require triangles $abw_a$ and $adw_a$. (c) Comparing neighboring links identifies their new corners as a single vertex $w$, producing the other four faces.}
\label{fig:octahedron-construction}
\end{figure}

Consider a vertex $v$ and label the corners of its square
link $a,b,c,d$ in cyclic order, as shown in \autoref{fig:octahedron-construction}(a).
The link at $a$ contains the edges $vb$ and $vd$, coming
from the triangles $vab$ and $vda$, respectively.
Completing this link to a square requires a fourth vertex
$w_a$, as shown in \autoref{fig:octahedron-construction}(b), giving rise to the triangles
$abw_a$ and $adw_a$. Similarly, completing the link at $b$
gives the triangles $abw_b$ and $bcw_b$.

Since the edge $ab$ belongs to exactly two triangles, one
of which is $vab$, we must have $w_a=w_b$. Repeating the
argument around the square gives
\[
    w_a=w_b=w_c=w_d=:w.
\]
This vertex differs from $v$ because it is the fourth
corner of the link at $a$. It also differs from each of
$a,b,c,d$, since no vertex belongs to its own link.
The two pyramids with apices $v$ and $w$ and common base
$abcd$ form the octahedron shown in \autoref{fig:octahedron-construction}(c).

Each of the six vertices of this octahedron already belongs
to four triangles. Consequently, no additional triangle
can contain any of these vertices. The octahedron therefore
forms a connected component of the residue support.
Repeating the argument for any remaining vertices shows
that the total number of vertices must be a multiple of
six, contradicting our assumption that all nine indices occur.

The crucial property in this argument is that every vertex
has a square link. Here this follows from the assumption
that all nine indices occur together with the tadpole bound.
It need not hold for an arbitrary flux configuration, as
the example in \autoref{fig:published-seven-indices}
illustrates.

\paragraph{Adding triangles with zero residue}

We have shown that a nonempty residue support contains at
least eight triangles, each contributing at least one unit
of charge. Since $\Nflux\leq 12$, at most four units of
charge remain. Each additional triangle with vanishing
residue contributes at least three units of charge, so
there can be at most one such triangle.

Suppose this triangle contains an index $i$ absent from
the residue support. Its coefficient would then be the
only nonzero term in the sum in \eqref{eq:conditions3}
for that index. It must therefore be divisible by
$\varpi^2$ and contribute at least $|\varpi^2|^2=9$
units of charge, exceeding the four units available.
Thus, when the residue support is nonempty, the flux support
and the residue support involve exactly the same indices

If the residue support is empty, the flux support contains
at most six distinct indices. If it is nonempty, at least
one index is missing from the residue support and no
triangle with vanishing residue can restore it. Thus every
supersymmetric Minkowski flux configuration at the Fermat
point of the $1^9$ model with $\tau=\omega$ and
$\Nflux\leq 12$ has at least one missing index.

For the standard swap orientifold, Section~\ref{sec:missing-index} then implies that every
such vacuum belongs to a family of supersymmetric Minkowski
vacua of complex dimension at least $18$. If one of the
two indices exchanged by the orientifold is missing, both
are missing and the lower bound increases to $27$.
The fluxes and the axiodilaton remain fixed throughout
this family.

\paragraph{Remark: Octahedral support at $N_{\mathrm{flux}}=8$.}
The preceding arguments provide a simple analytic proof
that the smallest nonzero flux charge is $8$, as found
in \cite{BBS2023}. Moreover, the corresponding flux support
is unique up to a relabelling of the indices.

Indeed, a nonempty residue support contributes at least
eight units of charge. If instead all residues vanish,
a nonzero flux of charge less than nine could contain at
most two triangles. Some index would then occur in exactly
one triangle, so \eqref{eq:conditions3} would require its
coefficient to be divisible by $\varpi^2$, contributing
at least nine units of charge. The lower bound of eight
is attained by the flux in \eqref{eq:octahedron}.

At $\Nflux=8$, we must therefore have exactly eight
triangles, all with coefficients of unit norm. Since
$3m\geq 4v$ and $v\geq 5$, we have $v=5$ or $6$.
If $v=5$, exactly two of the $\binom{5}{3}=10$ possible
triples are omitted. Since these are distinct, some index
occurs in exactly one of them. Of the six possible triples
containing this index, precisely five are retained.
Its link would therefore have five edges on four vertices,
a possibility we have already excluded.

Consequently, $v=6$ and every vertex belongs to exactly
four triangles. The square-link argument then forces the
octahedral support shown in \autoref{fig:published-octahedron}.

\section{Full moduli stabilisation in the $2^6$ model }
\label{sec:2^6}

In Section~\ref{sec:1^9} we showed that in the $1^9$ model
every quantised flux giving a supersymmetric Minkowski vacuum
at the Fermat point with $\tau=\omega$ and $\Nflux\leq 12$
has a missing index. We now turn to the undressed $\sigma_0$
orientifold of $2^6\times0$ defined in~\eqref{eq:26orientifold}.
Here the tadpole bound $\Nflux\leq 28$ allows fluxes involving
all six indices. Is full index support sufficient for complete
moduli stabilisation? To answer this question, we consider two
such fluxes at the Fermat point with $\tau=i$. The first leaves
a continuous family of supersymmetric Minkowski vacua, while
the second gives a mass to all $90$ complex-structure moduli
and the axiodilaton at quadratic order.

We use the basis $\chi_{\bell}$ of $(2,1)$-forms in the
normalisation of~\cite{BBGMSY}. At $\tau=i$, the periods
of $G$ must lie in $\mathbb Z[i]$ by~\eqref{eq:quantisation}.
Using~\eqref{eq:pairing26}, we have verified this condition for
all $3^6$ periods of each example. All charges are given in
covering-space units.

\subsection{An exact vacuum family with full index support}
\label{sec:no-missing-2^6}
Consider the following two-component flux of charge $16$
and Hessian rank $52$, listed in 
\cite{BBGMSY},
\begin{equation}\label{eq:two-six-flat-example}
 G_{16}=\frac{2+2i}{128}
       \bigl(\chi_{112222}+\chi_{221122}\bigr),
 \qquad N_{\rm flux}=16.
\end{equation}
The subscript in $G_{16}$ denotes the flux charge, whereas
the subscript in $G_7$ in~\eqref{eq:notoctahedron} counts the
distinct indices in the flux support. The two flux components involve, respectively, the index sets
$\{3,4,5,6\}$ and $\{1,2,5,6\}$, so no index is missing.
Nevertheless, a selection rule establishes an exact, all-order vacuum
family for this flux.

Indeed, both nonzero components of $G_{16}$ have $\ell_5=2$.
By the selection rule \eqref{eq:selection}, any nonzero
contribution to the Taylor expansion of $W$ therefore requires
\begin{equation}\label{eq:two-six-flat-selection}
    2+q_5+1\equiv0\pmod4,
    \qquad\text{or equivalently}\qquad
    q_5\equiv1\pmod4.
\end{equation}

We fix $\tau=i$ and restrict to the slice on which only
deformations whose monomials are even in $x_5$ are allowed
to vary. There are $45$ quartic monomials independent of
$x_5$ and $15$ of the form $x_5^2$ times a quadratic monomial
in the remaining five variables. The slice thus has complex
dimension $60$. Since any product of these monomials is
even in $x_5$, the selection rule
\eqref{eq:two-six-flat-selection} excludes every term in
the Taylor expansion of $W$ on this slice. Consequently,
$W$ and all its tangential derivatives vanish identically.

The axiodilaton F-term also vanishes identically on the
slice. Indeed, complex conjugation sends $\ell_5$ to
$4-\ell_5=2$, so the same selection rule applies to the
pairing of $\overline{G}_{16}$ with $\Omega(t)$. Since
$H=(\overline{G}_{16}-G_{16})/(2i)$, it follows that
\[
    \partial_\tau W=-\int H\wedge\Omega(t)=0
\]
throughout the slice.

The only remaining F-term equations are those associated
with the $30$ quartic deformation monomials odd in $x_5$.
We thus have at most $30$ holomorphic equations in $60$
complex variables, all vanishing at the Fermat point.
By the dimension argument of Section~\ref{sec:missing-index},
the local space of supersymmetric Minkowski vacua satisfies
\begin{equation}\label{eq:two-six-flat-dimension}
    \dim_{\tvac}\mathcal V_{16}\geq60-30=30.
\end{equation}
This lower bound holds even with the axiodilaton fixed.

On the other hand, the full $91\times91$ Hessian at the
Fermat point has rank $52$~\cite{BBGMSY}. As explained in
Section~\ref{sec:stabilisation}, the dimension of its kernel
provides an upper bound on the local dimension of the
vacuum space. Combining the two bounds gives
\begin{equation}\label{eq:two-six-flat-dimension-range}
    30\leq\dim_{\tvac}\mathcal V_{16}\leq91-52=39.
\end{equation}
Thus, of the $39$ complex fields massless at quadratic
order, at least $30$ remain unstabilised to all orders.

\subsection{Explicit solutions with all moduli stabilised}
\label{sec:fully-stabilised-2^6}
In the same period and flux normalization, take

\begin{equation}\label{eq:two-six-isolated-example}
\begin{aligned}
G=\frac{1+i}{128}\Big[&
4\chi_{111133}
+2\big(\chi_{131311}+\chi_{133111}
+\chi_{311311}-\chi_{313111}\big)\\
&-i\big(\chi_{121222}+\chi_{122122}+\chi_{211222}\big)
-\chi_{212122}+(1+i)\chi_{222211}\Big]
\end{aligned}
\end{equation}
To compute the charges and Hessian ranks of both examples, we write
\[
    G=\frac{1+i}{128}\sum_{\bell}c_{\bell}\chi_{\bell}.
\]
Only two types of components occur in
\eqref{eq:two-six-flat-example} and
\eqref{eq:two-six-isolated-example}. Define
$d_{\bell}=c_{\bell}$ for permutations of $111133$,
$d_{\bell}=2c_{\bell}$ for permutations of $112222$,
and $d_{\bell}=0$ otherwise. Equation~(3.22) of the published JHEP version of \cite{BBGMSY} then gives
\[
    \Nflux=\frac12\sum_{\bell}|d_{\bell}|^2,
\]
yielding $16$ and $28$, respectively. The latter saturates
the covering-space tadpole bound of the undressed
$\sigma_0$ orientifold of $2^6\times0$~\cite{MWY}.

Label the complex-structure moduli by
$I,J\in\{1,2,3\}^6$ with $\sum_a I_a=\sum_a J_a=10$.
For a flux component to contribute to the $(I,J)$ entry
of the Hessian, \eqref{eq:selection} requires
$\ell_a+I_a+J_a\equiv1\pmod4$ for each $a$. Each sum is
therefore at least $5$. Since the six sums add up to $30$,
each must equal $5$. Using $\Gamma(1/4)\Gamma(3/4)=\pi\sqrt{2}$, we find that the relative
factor between the two types of flux components is $2$
in both the complex-structure block and the mixed
axiodilaton entries. Removing common nonzero factors by
rescaling rows and columns gives a symmetric matrix $B$
of the same rank as the full Hessian, with entries
\[
    B_{IJ}=d_{5\mathbf{1}-I-J},
    \qquad B_{I\tau}=\overline{d_I},
    \qquad B_{\tau\tau}=0,
\]
where $\mathbf{1}=(1,1,1,1,1,1)$.
Exact Gaussian elimination gives rank $52$ for
\eqref{eq:two-six-flat-example}. For
\eqref{eq:two-six-isolated-example} we obtain
\[
    \det B=2^{129}3^2 5^4(-1+i)\neq0,
\]
showing that the full Hessian has rank $91$.
At a supersymmetric
Minkowski point, this Hessian is the Jacobian of the holomorphic
F-term equations $\partial_aW=0$. Its invertibility implies, by the
holomorphic inverse-function theorem, that the solution is locally
isolated. Thus all 90 complex-structure fields and the axiodilaton
are fixed locally by the flux superpotential, including the effect of
higher-order terms.

At the Fermat point with $\tau=i$, we found $200{,}159$
quantised flux configurations with $\Nflux=28$, each with a
Hessian of rank $91$. No two are related by any combination
of permutations of the six Landau--Ginzburg variables,
independent phase rotations $x_j\mapsto i^{m_j}x_j$, and
the $SL(2,\mathbb Z)$ stabiliser of $\tau=i$, generated on
the flux by $G\mapsto iG$. We do not claim that the catalogue
is exhaustive. The catalogue is available on
GitHub~\cite{GepnerFluxVacua}, where entry~3905 reproduces
the flux in~\eqref{eq:two-six-isolated-example}.

Both fluxes involve all six indices. The charge-$16$ flux
leaves a family of vacua of complex dimension at least $30$,
whereas the charge-$28$ flux fixes all $91$ fields at quadratic
order. Full index support is therefore insufficient for complete
stabilisation. In the $1^9$ model, the obstruction at the Fermat
point with $\tau=\omega$ and $\Nflux\leq12$ relies on the
additional fact that flux quantisation and the charge bound
force a missing index.

\section{Conclusions}

The existence of isolated supersymmetric Minkowski flux
vacua depends on how flux quantisation and the tadpole
bound constrain the flux support. In particular, these
constraints can force the flux to have a missing index,
meaning that the variable associated with a nontrivial
minimal-model factor is absent from every flux monomial.
We have shown that, in the models and orientifolds
considered in Section~\ref{sec:missing-index}, a single
missing index in a purely untwisted flux prevents a supersymmetric Minkowski vacuum
at the Fermat point from being isolated. The argument
has two steps. First, the period selection rules imply
that the flux superpotential vanishes identically along
a slice of deformations. Second, counting the remaining
F-term equations gives a lower bound on the local complex
dimension of the vacuum space. This bound is strictly
positive in all the cases analysed.

In the $1^9$ model at the Fermat point with $\tau=\omega=e^{2\pi i/3}$,
flux quantisation and the bound $N_{\mathrm{flux}}\leq12$ alone
force a missing index. In the standard swap orientifold, every
such supersymmetric Minkowski vacuum lies in a family of complex
dimension at least $18$. If either of the exchanged indices is
missing, the lower bound increases to $27$. The integral fluxes
and the axiodilaton are fixed along each family. The obstruction to
complete stabilisation therefore holds to all orders in the
complex-structure deformations, without requiring an exhaustive
classification of the allowed fluxes.

In the undressed $\sigma_0$ orientifold of $2^6\times0$, however,
flux quantisation and the tadpole bound $N_{\mathrm{flux}}\leq28$
allow fluxes with full index support. At the Fermat point and
$\tau=i$, the charge-$16$ example of
Section~\ref{sec:no-missing-2^6} nevertheless leaves an exact
vacuum family of complex dimension
at least $30$. The charge-$28$
example of Section~\ref{sec:fully-stabilised-2^6} saturates the
tadpole bound and has a Hessian of rank $91$, fixing all $90$
complex-structure moduli and the axiodilaton at quadratic order.
Our search yielded $200{,}159$ quantised charge-$28$
configurations with this property, inequivalent under
permutations of the six Landau--Ginzburg variables.

These results suggest three conjectures. In the standard swap
orientifold of the $1^9$ model, the choice
$\tau=e^{2\pi i/3}$ enters our proof through the arithmetic constraints
on the fluxes. We conjecture that the lower bound of $18$ on the
complex dimension of the vacuum space holds for arbitrary $\tau$
at the Fermat point, subject to $N_{\mathrm{flux}}\leq12$, with the
fluxes and $\tau$ held fixed along each family. It would also be
interesting to determine whether the obstruction to complete
stabilisation persists away from the Fermat point.

For the undressed $\sigma_0$ orientifold of $2^6\times0$, the minimum flux charge required
for an isolated vacuum at the Fermat point and $\tau=i$ remains
unknown. A closely related question concerns the dressed
$\widetilde{\sigma}_0$ orientifold of $2^6\times0^3$, which has
the same number of closed-string moduli but a lower tadpole bound
of $20$~\cite{MWY}. Motivated by preliminary calculations, we
conjecture that this orientifold admits no isolated supersymmetric
Minkowski flux vacua at the Fermat point and $\tau=i$ with
$N_{\mathrm{flux}}\leq20$. The charge-$16$ example illustrates
how selection rules beyond the missing-index criterion may
provide further obstructions to complete stabilisation.

Our third conjecture concerns the flux lattice of
Section~\ref{sec:2^6} at $N_{\mathrm{flux}}=28$. We conjecture
that supersymmetric Minkowski vacua at the Fermat point with
all $91$ fields massive at quadratic order exist precisely at
$\tau\in\{i,2i,4i,\tfrac12+i\}$ up to $SL(2,\mathbb Z)$
transformations. If established, this
would imply a lower bound $g_s\geq1/4$ on the string coupling
for these vacua.

Finally, the existence and stability of AdS and de Sitter
vacua in these orientifolds deserve further investigation.
The analysis of scalar masses in these cases requires
control of the K\"ahler potential. In four-dimensional AdS,
negative scalar masses squared are compatible with
perturbative stability provided they satisfy the
Breitenlohner--Freedman bound
$m^2L_{\mathrm{AdS}}^2\geq-9/4$.

Of particular interest is the fate of the flat directions
identified in the $1^9$ model upon breaking supersymmetry.
Supersymmetry-breaking $(1,2)$ fluxes contribute to the
D3-brane charge with the opposite sign to $(2,1)$ fluxes.
Consequently, the argument of Section~\ref{sec:1^9}
forcing at least one index to be missing no longer applies.
It would be interesting to investigate whether all flat
directions can be lifted in this setting and whether
metastable de Sitter vacua can be obtained.

A challenge in addressing this question is the limited
control over corrections to the K\"ahler potential at
strong coupling. As demonstrated in~\cite{CHV}, discrete
symmetries can nevertheless protect the existence of
de Sitter critical points against such corrections.
Their stability, however, generally depends on the
corrected K\"ahler potential. All de Sitter critical points
found in the $2^6$ model in~\cite{CHV} exhibit at least
one tachyonic direction at the classical level.
Whether a similar instability is unavoidable in the
$1^9$ model remains an open question.

\section*{AI disclosure}
We used ChatGPT and Claude in the exploratory and drafting phases of this work. The final version of the paper was written by the authors. The proofs have been rewritten and checked by the authors and can be followed without computer assistance. The computational results have been independently verified using Mathematica codes written by the authors. The authors take full responsibility for the content of this paper. 

\section*{Acknowledgments}
M.G.'s research was funded in part by the French National Research Agency (ANR) under the project ANR-26-CE57-3203-01 BEYONDSUGRA. The work of KB and QY is supported by the NSF grant PHY-2112859 and endowment funds from
the Mitchell Family Foundation. The work of MM is supported by the \'Ecole Normale Sup\'erieure de Lyon via a CDSN doctoral grant.

\FloatBarrier
\appendix
\section{Convergence of the period expansion}\label{app:period-convergence}

We prove local convergence for untwisted marginal deformations
of the A-type models considered here. We first give a sharper
estimate for the $1^9$ model.

On each product of Fermat thimble rays, write $x_i^3=y_i^3$,
with $y_i\geq0$; the phases of the $x_i$ differ by cube roots
of unity. The arithmetic--geometric mean inequality gives
\[
 |x_ix_jx_k|
 =y_iy_jy_k
 \leq\frac{y_i^3+y_j^3+y_k^3}{3}
 \leq\frac13\sum_{l=1}^{9}y_l^3.
\]

Consequently, for $\sum_{i<j<k}|t_{ijk}|<3$,
\begin{equation}\label{sfour-majorant}
 \left|e^{-\mathcal W(x;t)}\right|
 \leq
 \exp\left[
 -\left(1-\frac13\sum_{i<j<k}|t_{ijk}|\right)
       \sum_{i=1}^{9}y_i^3
 \right].
\end{equation}
The sum in~\eqref{sfour-majorant} runs over all $84$ coefficients
before the orientifold projection. In particular, a coefficient
shared by two exchanged monomials is counted twice.

For arbitrary levels, set $d_i=k_i+2$ and $y_i=|x_i|$, so that
$x_i^{d_i}=y_i^{d_i}$ on each Fermat thimble ray. For an untwisted
marginal monomial $M_I=\prod_i x_i^{a_i}$, the weights
$w_i=a_i/d_i$ satisfy $\sum_i w_i=1$. The weighted
arithmetic--geometric mean inequality gives
\[
 |M_I|=\prod_{i:\,w_i>0}(y_i^{d_i})^{w_i}
 \leq\sum_i w_i y_i^{d_i}\leq\sum_i y_i^{d_i}.
\]
Counting the coefficients before projection as above, we obtain
the uniform bound
\[
 \left|e^{-\mathcal W(x;t)}\right|
 \leq \exp\!\left[-(1-\rho)\sum_i y_i^{d_i}\right]
 \qquad\text{for}\quad \sum_I|t^I|\leq\rho<1.
\]
Any finite number of derivatives with respect to the deformation
parameters inserts a polynomial, which remains integrable against
this exponential. We may therefore differentiate under the integral.

By the thimble representation in Appendix~A of~\cite{BGWW},
the periods are finite linear combinations of these integrals.
The periods and the flux superpotential~\eqref{eq:GVW} are thus
holomorphic near the Fermat point, where their Taylor series
converge. The vanishing Taylor coefficients on the slices used
in the text therefore establish holomorphic identities there.
A common nonvanishing holomorphic rescaling of $\Omega$ preserves
the equations $W=\mathrm{d}W=0$.

This estimate concerns untwisted deformations. In the
$1^3\times4_A^3\times0$ example, the vanishing of
$\left.\partial_T W\right|_{T=0}$ follows separately from the
quantum $\mathbb Z_6$ symmetry. For purely untwisted flux, this
symmetry leaves $W$ invariant and sends $T$ to $-T$, as discussed
in Section~\ref{sec:missing-index}.

\end{document}